\documentclass[aps,prl,reprint,superscriptaddress,floatfix,nobalancelastpage,longbibliography,nofootinbib]{revtex4-2}

\usepackage{amsmath}
\usepackage{amssymb}
\usepackage{dsfont}
\usepackage{graphicx}
\usepackage{booktabs}
\usepackage{xcolor}
\definecolor{linkblue}{RGB}{0,70,140}
\definecolor{citegreen}{RGB}{0,110,50}
\definecolor{urlred}{RGB}{160,0,0}
\usepackage{microtype}
\usepackage{hyperref}
\hypersetup{
  colorlinks = true,
  linkcolor  = linkblue,
  citecolor  = citegreen,
  urlcolor   = urlred,
  pdftitle  = {Imaging the Interplay of Kinetic and Superexchange Magnetism in the t-t' Hubbard Model},
  pdfauthor = {Liyang Qiu, Robin Groth, Luca Muscarella, Andreas von Haaren, Titus Franz, Immanuel Bloch, Philipp M. Preiss},
}

\newcommand{\Ham}{\hat{\mathcal{H}}}
\renewcommand{\hbar}{\mathchar'26\mkern-9mu h}
\newcommand{\Aap}{A_{2\mathrm{p}}}
\newcommand{\Abp}{A_{3\mathrm{p}}}
\newcommand{\tsl}{t_{\mathrm{s}}}
\newcommand{\tpl}{t_{\mathrm{p}}}
\newcommand{\Sfac}{S}
\newcommand{\ind}{\mathds{1}}
\newcommand{\E}{\mathbb{E}}
\newcommand{\rr}{\mathbf{r}}

\begin{document}

\title{Imaging the Interplay of Kinetic and Superexchange Magnetism in the\texorpdfstring{\\}{ } \texorpdfstring{$t$--$t^\prime$}{t-t'} Hubbard Model}

\author{Liyang Qiu\textsuperscript{*,\textdagger}}
\affiliation{Max-Planck-Institut f\"ur Quantenoptik, 85748 Garching, Germany}
\affiliation{Munich Center for Quantum Science and Technology, 80799 Munich, Germany}

\author{Robin Groth\textsuperscript{*}}
\affiliation{Max-Planck-Institut f\"ur Quantenoptik, 85748 Garching, Germany}
\affiliation{Munich Center for Quantum Science and Technology, 80799 Munich, Germany}

\author{Luca Muscarella}
\affiliation{Max-Planck-Institut f\"ur Quantenoptik, 85748 Garching, Germany}
\affiliation{Munich Center for Quantum Science and Technology, 80799 Munich, Germany}

\author{Andreas~von~Haaren}
\affiliation{Max-Planck-Institut f\"ur Quantenoptik, 85748 Garching, Germany}
\affiliation{Munich Center for Quantum Science and Technology, 80799 Munich, Germany}

\author{Titus Franz}
\affiliation{Max-Planck-Institut f\"ur Quantenoptik, 85748 Garching, Germany}
\affiliation{Munich Center for Quantum Science and Technology, 80799 Munich, Germany}

\author{Immanuel Bloch}
\affiliation{Max-Planck-Institut f\"ur Quantenoptik, 85748 Garching, Germany}
\affiliation{Munich Center for Quantum Science and Technology, 80799 Munich, Germany}
\affiliation{Fakult\"at f\"ur Physik, Ludwig-Maximilians-Universit\"at, 80799 Munich, Germany}

\author{Philipp M. Preiss}
\affiliation{Max-Planck-Institut f\"ur Quantenoptik, 85748 Garching, Germany}
\affiliation{Munich Center for Quantum Science and Technology, 80799 Munich, Germany}

\date{\today}

\begin{abstract}

  In the square-lattice Fermi--Hubbard model, diagonal tunneling $t^\prime$ breaks particle--hole symmetry and can change the balance between antiferromagnetism, stripes, and superconductivity. Here we realize this model with ultracold atoms and image the spin environment of holes and doubly occupied sites (doublons). We observe kinetic magnetism from dopants moving around triangular loops closed by $t^\prime$, with opposite sign for holes and doublons. Unlike on triangular lattices, it acts within a nearly unfrustrated antiferromagnet and competes with superexchange on different bonds for the two dopant types. Two nearby holes merge their dressings into a compact spin texture, whereas two doublons remain separately dressed. These configurations are compatible with precursors of stripes and pairs and show microscopically how $t^\prime$ shapes the quantum phases of doped Mott insulators.

\end{abstract}

\maketitle
{\renewcommand{\thefootnote}{}%
\footnotetext{\textsuperscript{*}These authors contributed equally to this work.\\
\textsuperscript{\textdagger}Corresponding author: \href{mailto:liyang.qiu@mpq.mpg.de}{liyang.qiu@mpq.mpg.de}}}

\begin{figure*}[tb]
  \centering
  \includegraphics[width=\textwidth]{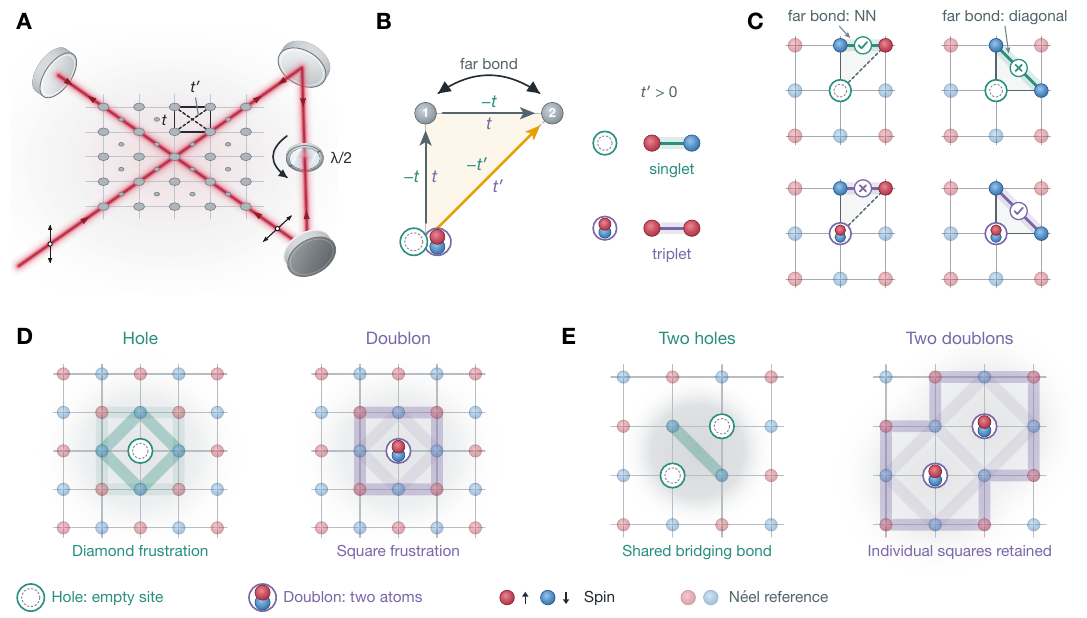}
  \caption{%
    \textbf{Loop interference of holes and doublons in the $t$--$t^\prime$ Hubbard model.}
    (\textbf{A})~A single beam, folded and retroreflected, forms a square lattice with diagonal tunneling $t^\prime$, which is set by a half-wave plate ($\lambda/2$) between the two passes.
    (\textbf{B})~Kinetic magnetism on a $t$--$t$--$t^\prime$ triangle for a hole and a doublon. A dopant reaches site 2 either directly (orange) or via site 1 (gray). The two final states differ by an exchange of the spins initially on the far bond 1--2 (double-headed arrow), which gives a factor $-1$ for a singlet and $+1$ for a triplet. For $t^\prime>0$, the two paths therefore interfere constructively for a doublon next to a triplet. For a hole, all tunneling amplitudes change sign, and the paths interfere constructively next to a singlet.
    (\textbf{C}) Check marks (crosses) indicate where the far-bond state favored in (B)
    agrees (competes) with the background antiferromagnetic alignment. NN, nearest-neighbor.
    (\textbf{D})~Single-dopant dressing. Shading schematically indicates how strongly the antiferromagnetic alignment on each bond is frustrated. Nearest-neighbor tunneling of the dopant frustrates both bond families. Kinetic magnetism adds to this frustration on the diamond around a hole and on the square around a doublon, and reduces it on the other family (crosses and check marks in C).
    (\textbf{E})~Two dopants on opposite corners of a plaquette. Two holes share their dressing on the bridging diagonal bond in a compact structure compatible with a local pair, whereas two doublons retain their individual squares.
  }
  \label{fig:1}
\end{figure*}

In the copper oxides, doping a Mott insulator brings antiferromagnetism, stripes of intertwined spin and charge order, and unconventional superconductivity into competition within a narrow range of doping \cite{tranquada1995,lee2006,fradkin2015,keimer2015}. How this competition is resolved differs between hole- and electron-doped compounds \cite{armitage2010}. The square-lattice Fermi--Hubbard model, in which fermions tunnel between neighboring sites and repel on site, is widely regarded as the minimal model for this competition \cite{arovas2022,qin2022}. With nearest-neighbor tunneling $t$ alone, however, controlled numerics for the ground state near one-eighth doping find filled stripes rather than superconductivity \cite{zheng2017,qin2020}. The pure model is also particle--hole symmetric, so the asymmetry between the two doping directions requires physics beyond nearest-neighbor tunneling.

Diagonal tunneling $t^\prime$, acting equally along both diagonals of each plaquette, is a minimal extension that breaks particle--hole symmetry but preserves the fourfold ($C_4$) symmetry of the square lattice. Numerical studies of the Hubbard and related $t$--$J$ models find that $t^\prime$ can change the doping range over which antiferromagnetic correlations survive, the period and filling of stripes, and the strength of superconducting correlations \cite{huang2018,jiang2019,jiang2021,xu2024}. Yet which doping direction favors stronger pairing or long-range superconducting order remains debated \cite{white1999,jiang2021,jiang2024,xu2024}. At weak coupling, the effect of $t^\prime$ is discussed in terms of Fermi-surface geometry \cite{honerkamp2001}; at strong coupling, in terms of how moving carriers rearrange the spins \cite{white1999,zhao2022,lu2024a}. In that regime, $t^\prime$ enters dopant motion at first order, with opposite sign for holes and doublons \cite{gagliano1990,bala1995,tohyama1994,martins2001}, but enters spin exchange only at second order, leaving the antiferromagnet nearly unfrustrated.
Theoretical studies have asked how $t^\prime$ reshapes the spin dressing of individual dopants \cite{lu2024a,pereira2025} and how this dressing reorganizes when two dopants meet \cite{white1997,white1999,blomquist2021,zhao2022,blatz2025,zhang2026d}.

Ultracold fermions in optical lattices are a clean and tunable realization of the Hubbard model \cite{esslinger2010,tarruell2018,gross2017}. Quantum gas microscopy with spin and charge resolution \cite{boll2016,koepsell2020,hartke2020,yan2022} records real-space snapshots of the many-body state, from which multipoint correlations around individual dopants can be extracted \cite{gross2021,bakr2025}. In square-lattice and ladder systems, such snapshots have revealed the magnetic environment of individual dopants and their collective organization \cite{bohrdt2021,bakr2025,chalopin2026}. Two-point spin correlations have also been studied across a tunable single-diagonal lattice interpolating between square and triangular geometries \cite{xu2023}. On triangular lattices, where the antiferromagnet itself is frustrated, microscopy has shown kinetic magnetism, with antiferromagnetic correlations around holes and ferromagnetic correlations around doublons \cite{prichard2024,lebrat2024}. However, the $C_4$-symmetric $t$--$t^\prime$ model, with weak tunneling along both diagonals and an intact antiferromagnet, has not yet been realized with cold atoms, and how $t^\prime$ acts on individual dopants has not been observed.

Here we realize the $t$--$t^\prime$ Fermi--Hubbard model with ultracold $^6$Li atoms in an optical lattice with tunable tunneling along both diagonals. Site-resolved measurements reveal characteristic spin environments around holes and doublons. Together with their spin dressing, the two dopant types act as distinct carriers. Doublons mainly weaken the antiparallel alignment of nearest neighbors, whereas holes mainly weaken the parallel alignment of diagonal neighbors. We observe this both in the bulk correlations and around individual dopants (Fig.~\ref{fig:1}D). On a shared plaquette, two holes develop a compact spin texture with a strongly enhanced antiparallel correlation on the bond between the two remaining spins, whereas two doublons largely retain their individual dressing (Fig.~\ref{fig:1}E). All of these asymmetries can be understood from the competition between superexchange and the kinetic magnetism generated by dopants moving around the triangular loops closed by $t^\prime$. For holes and doublons, this competition takes place on different bonds (Fig.~\ref{fig:1}, B to E). Our results provide a microscopic starting point for understanding how diagonal tunneling shapes the doped Mott insulator.

\section*{Kinetic magnetism on a square lattice}

Our optical lattice is formed by a single folded, retroreflected beam whose two passes cross at the atoms (Fig.~\ref{fig:1}A). A half-wave plate between the passes sets their interference, and thereby the potential barriers along both diagonals, which tunes $t^\prime$ \cite{sm}.

\begin{figure*}[tb]
  \centering
  \includegraphics[width=\linewidth]{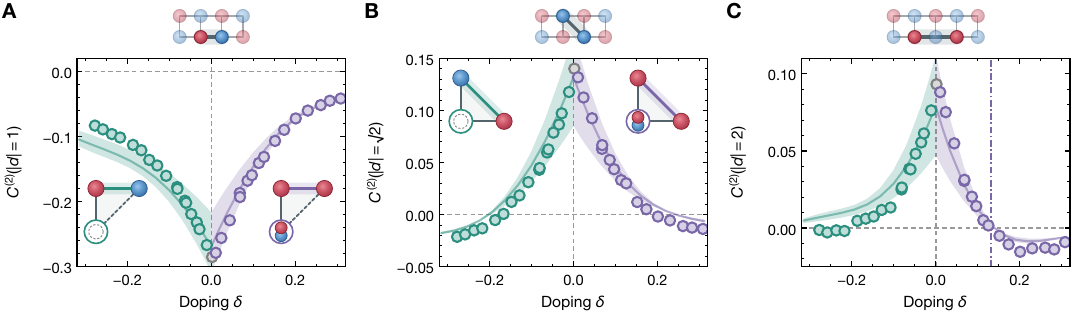}
  \caption{%
    \textbf{Hole--doublon asymmetry in magnetism.}
    Spin correlations $C^{(2)}$ versus doping $\delta$ at distances $|\mathbf{d}| = 1$ (\textbf{A}), $\sqrt{2}$ (\textbf{B}), and $2$ (\textbf{C}). Green, purple, and gray symbols denote hole doping ($\delta < 0$), doublon doping ($\delta > 0$), and half filling. Each point corresponds to one setting of the chemical potential.
    (\textbf{A} and \textbf{B}) Insets show the $t$--$t$--$t^\prime$ triangle whose far bond is the plotted bond, with the far-bond state favored by kinetic magnetism for a hole (left) and a doublon (right). With increasing absolute doping $|\delta|$, correlations at distance $1$ decay faster on the doublon-doped side, whereas those at distance $\sqrt{2}$ decay faster on the hole-doped side.
    (\textbf{C}) On the doublon side, $C^{(2)}$ changes sign at $\delta_0 \approx 0.13$, marked by the dash-dotted purple line. On the hole side, $C^{(2)}$ approaches zero, and no negative correlation is resolved over the doping range shown.
    Solid lines show tanTRG calculations on a $16 \times 4$ cylinder at $U/t = 11.2$, $t^\prime/t = 0.14$, and $T/t = 0.25$. Shaded bands span $T/t = 0.20$ to $0.33$~\cite{sm}. Error bars (1 bootstrap standard error of the mean, s.e.m.) are smaller than the symbols.
  }
  \label{fig:2}
\end{figure*}

In the lowest band of this lattice, the atoms realize the $t$--$t^\prime$ Hubbard model,
\begin{equation}
  \Ham = -t\sum_{\langle ij\rangle,\sigma}\hat c^\dagger_{i\sigma}\hat c_{j\sigma} - t^\prime\sum_{\langle\langle ij\rangle\rangle,\sigma}\hat c^\dagger_{i\sigma}\hat c_{j\sigma} + U\sum_i \hat n_{i\uparrow}\hat n_{i\downarrow},
  \label{eq:H}
\end{equation}
where $t$ and $t^\prime$ are the tunneling amplitudes between nearest neighbors $\langle ij\rangle$ and diagonal neighbors $\langle\langle ij\rangle\rangle$, the diagonal sum running over both diagonals of every plaquette, and $U$ is the on-site interaction, which we set with a Feshbach resonance \cite{sm}. We work at $t^\prime/t=+0.14$ and $U/t=11.2$. A reservoir sets the density of the balanced spin mixture in a homogeneous analysis region. Spin- and density-resolved imaging identifies singly occupied sites, holes, and doublons \cite{boll2016,koepsell2020}, and the measured density $n$ defines the doping $\delta = n-1$.

Diagonal tunneling closes triangular loops in the square lattice, where each diagonal bond forms a $t$--$t$--$t^\prime$ triangle with two nearest-neighbor bonds (Fig.~\ref{fig:1}B). On such a triangle, a dopant can reach another site along two paths, directly across the connecting bond or in two steps via the third site. For a single particle and $t^\prime>0$, the two paths interfere constructively. For a hole, the sign of the tunneling matrix element is reversed, and the paths interfere destructively, so that its motion is kinetically frustrated. In a spin background, however, the two paths differ by an exchange of the two spins on the bond opposite the dopant, which we refer to as the far bond. If these spins form a singlet, the exchange contributes an additional sign change, which relieves the frustration of the hole. A doublon tunnels with the sign of a particle and is therefore unfrustrated next to a triplet, for which the exchange leaves the sign unchanged. The kinetic energy of a dopant thus depends on the spin state of the far bond. The dopant lowers it by building up the favored correlation, so that its motion itself generates magnetic correlations. This is the mechanism of kinetic magnetism \cite{martins2001,haerter2005,morera2022,pereira2025,zhang2026d,ciorciaro2023,xu2023,lebrat2024,prichard2024}.

The diagonal tunneling thereby breaks the particle--hole symmetry of the square-lattice Hubbard model. A particle--hole transformation leaves $t$ and $U$ unchanged but maps $(\delta,t^\prime)$ to $(-\delta,-t^\prime)$, so that a doublon at $t^\prime$ is equivalent to a hole at $-t^\prime$ and the kinetic spin preferences of the two dopant types are exchanged. In the single-band description of the cuprates, $t^\prime<0$ for both hole and electron doping \cite{tohyama1994,lee2006}. With $t^\prime > 0$ in our system, doublon doping therefore corresponds to hole doping in the cuprate convention, and hole doping to electron doping.

On the square lattice with $t^\prime$, kinetic magnetism acts on a background dominated by nearest-neighbor superexchange. To leading order in the strong-coupling expansion, $J=4t^2/U\simeq0.36t$ and $J^\prime=4t^{\prime 2}/U$, so that $J^\prime/J\approx0.02$. At half filling, the background therefore remains predominantly N\'eel-correlated, antiparallel on nearest-neighbor and parallel on diagonal bonds. The far bonds of the twelve triangles around a dopant fall into two bond families (Fig.~\ref{fig:1}C). Four are diagonal bonds and form a diamond around the dopant, and eight are nearest-neighbor bonds and form a square (Fig.~\ref{fig:1}D). A hole's singlet preference therefore competes with the background N\'eel correlations on the diamond and reinforces them on the square. The roles are reversed for a doublon's triplet preference, so that the two dopant types are expected to frustrate the antiferromagnet on different bonds. Through nearest-neighbor tunneling, both dopant types frustrate the antiferromagnet alike and thereby form magnetic polarons \cite{grusdt2018,koepsell2019}. On top of this common dressing, the triangular-loop picture predicts that a hole shifts all twelve far bonds toward antiparallel alignment and a doublon toward parallel alignment, irrespective of whether the bond is antiparallel or parallel in the N\'eel background. The hole--doublon difference isolates this shift and therefore tests this picture directly.

\section*{Magnetism}

We first examine how holes and doublons affect the bulk antiferromagnetic correlations. We refer to two spins separated by $\mathbf{d}$ as a bond and measure their alignment by the connected spin correlation
\begin{equation}
  C^{(2)}(\mathbf{r}_0,\mathbf{d}) = 4\big(\langle\hat S^z_{\mathbf{r}_0-\mathbf{d}/2}\hat S^z_{\mathbf{r}_0+\mathbf{d}/2}\rangle-\langle\hat S^z_{\mathbf{r}_0-\mathbf{d}/2}\rangle\langle\hat S^z_{\mathbf{r}_0+\mathbf{d}/2}\rangle\big),
  \label{eq:c2}
\end{equation}
where $\mathbf{r}_0$ is the bond center. We denote by $C^{(2)}(\mathbf{d})$ its average over $\mathbf{r}_0$ in the analysis region.
Near half filling, the correlations are negative at $|\mathbf{d}|=1$ and positive at $|\mathbf{d}|=\sqrt{2}$ and $2$, as expected for an antiferromagnet, and the two doping sides almost coincide (Fig.~\ref{fig:2}). We compare the data with finite-temperature calculations using the tangent-space tensor renormalization group (tanTRG; lines in Fig.~\ref{fig:2}) \cite{li2023tantrg,sm}. From the nearest-neighbor correlation, we estimate $T/t \approx 0.23$ at half filling. For $-0.15 < \delta < 0.3$, the temperature varies with doping between $0.20$ and $0.33$ and is higher on the hole-doped side, which we attribute to technical heating \cite{sm}. At these temperatures, the calculations also capture the diagonal correlation on both doping sides (Fig.~\ref{fig:2}B) and the characteristic sign change at $|\mathbf{d}|=2$ on the doublon side (Fig.~\ref{fig:2}C).

\begin{figure*}[tb]
  \centering
  \includegraphics[width=\textwidth]{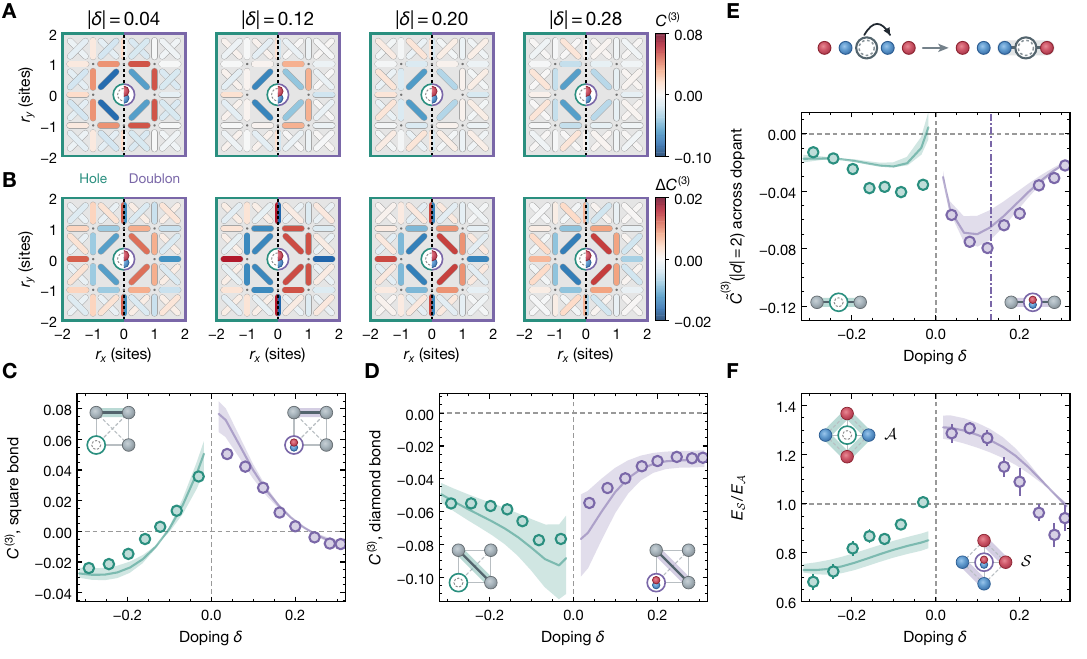}
  \caption{%
    \textbf{Magnetic dressing of a single dopant.}
    (\textbf{A}) Dopant-conditioned spin correlations $C^{(3)}$ (Eq.~\ref{eq:c3}) at four values of $|\delta|$, with holes ($\delta<0$) on the left and doublons ($\delta>0$) on the right of each map. Red (blue) marks a shift toward parallel (antiparallel) alignment relative to the unconditioned ensemble.
    (\textbf{B}) Hole--doublon asymmetry of the maps in (A), $\Delta C^{(3)} = \pm[C^{(3)}(-|\delta|)-C^{(3)}(|\delta|)]/2$, with the upper (lower) sign for the hole (doublon) half. It is the deviation of each map from the mean of the two.
    (\textbf{C} and \textbf{D}) $C^{(3)}$ versus $\delta$ on one bond of the square (\textbf{C}) and of the diamond (\textbf{D}), marked in the insets for a hole (left) and a doublon (right).
    (\textbf{E}) Bare correlation $\tilde C^{(3)}$, the first term of Eq.~\ref{eq:c3}, of the two spins across the dopant ($|\mathbf d| = 2$) versus $\delta$. Top: one hop of the dopant makes the two aligned spins across it (blue) nearest neighbors. Insets: the two spins across a hole (left) and a doublon (right). The dash-dotted purple line marks $\delta_0$, where $C^{(2)}(|\mathbf d|=2)$ changes sign (Fig.~\ref{fig:2}C).
    (\textbf{F}) Ratio $E_\mathcal{S}/E_\mathcal{A}$ of the enhancements of the split
    ($\mathcal{S}$, $\uparrow\uparrow\downarrow\downarrow$) and alternating
    ($\mathcal{A}$, $\uparrow\downarrow\uparrow\downarrow$) configurations of the four spins next to a dopant whose neighbors are all singly occupied. The ratio is one when the dopant leaves its neighbors unchanged.
    All data are symmetrized over the point group of the square lattice. Lines and bands, tanTRG as in Fig.~\ref{fig:2}. Error bars, 1 bootstrap s.e.m.
  }
  \label{fig:3}
\end{figure*}

Without dopants, diagonal tunneling is expected to leave the spin correlations nearly unchanged, since the diagonal superexchange is negligible. This differs from triangular lattices, where frustration alters the antiferromagnet already at half filling \cite{xu2023,mongkolkiattichai2023,lebrat2024}. Away from half filling, however, the asymmetry between hole and doublon doping is opposite on the two bond families (Fig.~\ref{fig:2}, A and B). The nearest-neighbor antiferromagnetic correlations decrease faster with doublon doping than with hole doping. On diagonal bonds, in contrast, the initially positive correlation decreases faster with hole doping and crosses zero at lower doping. This is the pattern expected from the far-bond preferences of the two dopant types (Fig.~\ref{fig:1}C).

The correlation at $|\mathbf{d}|=2$, which connects two sites of the same sublattice and lies on none of the far bonds, tests how the two dopant types affect the staggered pattern of the antiferromagnet itself (Fig.~\ref{fig:2}C). The triplet tendency of doublons acts on the nearest-neighbor bonds and directly opposes superexchange. The antiferromagnetic correlations are therefore expected to be more fragile on the doublon side. For holes, $C^{(2)}(|\mathbf{d}|=2)$ decays toward zero without a resolved negative signal over the whole doping range. For doublons, however, it changes sign already near one-eighth doping, at $\delta_0 = 0.13 \pm 0.01$ (dash-dotted line in Fig.~\ref{fig:2}C), while nearest-neighbor antiferromagnetic correlations are still strong. Two spins on the same sublattice can be anticorrelated only if the staggered pattern changes phase within two lattice spacings. A commensurate pattern of reduced amplitude or range would keep them aligned. We trace this phase change below to the dressing of individual doublons (Fig.~\ref{fig:3}, E and F). Earlier measurements without diagonal tunneling, at higher temperature, found this sign change only at much higher doping \cite{koepsell2021}. In a control measurement at $t^\prime/t \approx 0.03$, the hole--doublon differences on nearest-neighbor and diagonal bonds largely vanish, and $C^{(2)}(|\mathbf{d}|=2)$ on the doublon side reaches zero only near $\delta \approx 0.2$ and stays close to zero beyond \cite{sm}.

\section*{Single dopant}

To locate the spin response around a dopant, we evaluate the same spin correlation only in snapshots with a dopant at $\mathbf{r}_0$ and subtract the background,
\begin{equation}
  \begin{split}
  C^{(3)}(\mathbf{r}_0,\mathbf{r},\mathbf{d}) ={}& 4\frac{\langle \hat n^{\mathrm d}_{\mathbf{r}_0}\hat S^z_{\mathbf{r}_0+\mathbf{r}+\mathbf{d}/2}\hat S^z_{\mathbf{r}_0+\mathbf{r}-\mathbf{d}/2}\rangle}{\langle \hat n^{\mathrm d}_{\mathbf{r}_0}\rangle}\\
  &- C^{(2)}(\mathbf{r}_0+\mathbf{r},\mathbf{d}),
  \end{split}
  \label{eq:c3}
\end{equation}
where $\hat n^{\mathrm d}$ projects onto a hole for $\delta<0$ and a doublon for $\delta>0$, $\mathbf{d}$ is the bond vector and $\mathbf{r}$ the position of the bond center relative to the dopant. The background is the local correlation of Eq.~\ref{eq:c2} at the position of the bond. We denote by $C^{(3)}(\mathbf{r},\mathbf{d})$ the average over the dopant positions $\mathbf{r}_0$ in the analysis region, weighted by the dopant density $\langle \hat n^{\mathrm d}_{\mathbf{r}_0}\rangle$ \cite{sm}. In our spin-balanced ensemble, $C^{(3)}$ measures how the spin correlation of a bond changes in the presence of the dopant. A positive value denotes a shift toward parallel alignment, not necessarily a parallel bond.

\begin{figure*}[tb]
  \centering
  \includegraphics[width=\textwidth]{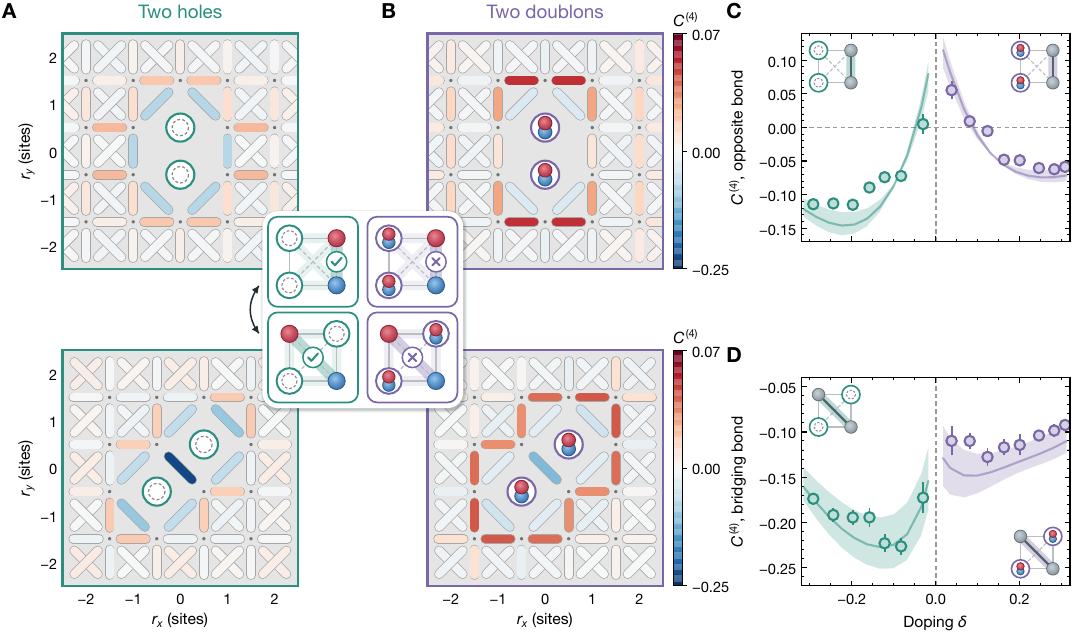}%
  \caption{%
    \textbf{Magnetic dressing of two dopants.}
    (\textbf{A} and \textbf{B}) Pair-conditioned spin correlations $C^{(4)}$ (Eq.~\ref{eq:c4}) at $|\delta| = 0.08$ for two holes (\textbf{A}) and two doublons (\textbf{B}). The maps are centered on the pair, with the dopants on axial neighbors in the top row and diagonal neighbors in the bottom row. $C^{(4)}$ is the spin correlation around the pair relative to the unconditioned ensemble. Note the asymmetric color scale.
    Center: schematic of a theoretical plaquette motif with two holes
    resonating between the axial and the diagonal configuration (arrow). The far
    bond shared by the triangular loops of both dopants favors a singlet for holes and a
    triplet for doublons. Check marks (crosses) indicate where this agrees (competes) with a
    shared singlet on the plaquette.
    (\textbf{C}) $C^{(4)}$ versus $\delta$ on the nearest-neighbor bonds opposite the axial pair (insets, two holes left and two doublons right).
    (\textbf{D}) $C^{(4)}$ versus $\delta$ on the bond bridging the diagonal pair (insets as in C).
    Lines and bands, tanTRG as in Fig.~\ref{fig:2}. Error bars, 1 bootstrap s.e.m.
  }
  \label{fig:4}
\end{figure*}

At low doping, both dopant types retain the characteristic geometry of a square-lattice magnetic polaron \cite{koepsell2019,koepsell2021,grusdt2018,tulipman2026}, with the square shifted toward parallel and the diamond toward antiparallel alignment (Fig.~\ref{fig:3}A). The magnitudes of the two shifts, however, depend on the dopant type, with a markedly larger shift of the square around a doublon and of the diamond around a hole (Fig.~\ref{fig:3}, A, C, and D).%

To isolate the contribution of $t^\prime$, Fig.~\ref{fig:3}B shows half the difference between the hole and doublon maps at equal $|\delta|$. Without $t^\prime$, particle--hole symmetry makes the two maps identical, so this difference removes the dressing common to both dopant types and retains only the part that is odd under particle--hole exchange. In each quadrant, the dominant signal lies on two square bonds and one diamond bond, the far bonds of the three $t$--$t$--$t^\prime$ triangles that contain the dopant. On all three bonds, the correlations are more antiparallel around a hole than around a doublon. In our system, kinetic magnetism thus acts within a robust antiferromagnet and competes with superexchange on specific bonds next to the dopant, the diagonal bonds for a hole and the nearest-neighbor bonds for a doublon. On triangular lattices, in contrast, the antiferromagnet is itself frustrated and kinetic magnetism sets the sign of the correlations next to a dopant \cite{lebrat2024,prichard2024}.

The dependence of the two shifts on the dopant type follows from superimposing two dressing mechanisms. A simple way to understand the common texture is a string-based picture of the magnetic polaron, in which a moving dopant displaces the spins along its path, shifting the square toward parallel and the diamond toward antiparallel alignment for holes and doublons alike \cite{grusdt2018,chiu2019,koepsell2019}. Kinetic magnetism adds a shift that has the same sign on all far bonds but is opposite for holes and doublons (Fig.~\ref{fig:3}B). It therefore enlarges the shift of the square around a doublon and that of the diamond around a hole.

The distinction persists with increasing doping (Fig.~\ref{fig:3}, C and D). The square shifts toward antiparallel alignment around both dopant types and changes sign, at lower doping around a hole. At the highest doping shown, the diamond shift around a hole remains pronounced, while around a doublon it has weakened to less than half of its low-doping value. The loss of the doublon dressing accompanies the stronger disruption of the magnetic background in Fig.~\ref{fig:2}.

The dressing also accounts for the sign change of the same-sublattice correlation on the doublon side (Fig.~\ref{fig:2}C). A single hop along a N\'eel row places the spins on either side of the dopant on opposite sublattices (Fig.~\ref{fig:3}E, top). Accordingly, the two spins across a dopant are antiparallel on average for both dopant types. The effect is stronger around a doublon at every doping (Fig.~\ref{fig:3}E). Here we show the bare correlation $\tilde C^{(3)}$, the first term of Eq.~\ref{eq:c3}, since its sign gives the actual alignment of the two spins.

The stronger reversal around a doublon can be understood by resolving the spin configurations of the four neighbors of the dopant. The motion of the dopant through the antiferromagnetic background suppresses the fully aligned configuration of the four neighbors that the N\'eel pattern would give. We therefore compare the two configurations with zero total $S^z$, which differ only in how the spins are arranged. The alternating configuration $\mathcal{A}$ ($\uparrow\downarrow\uparrow\downarrow$) has all four diamond bonds antiparallel, whereas in the split configuration $\mathcal{S}$ ($\uparrow\uparrow\downarrow\downarrow$) two of them are parallel and the spins across the dopant are reversed, making the dopant a local phase slip of the staggered pattern. The triplet tendency of a doublon on the diamond bonds is therefore expected to shift the balance toward $\mathcal{S}$, and the singlet tendency of a hole toward $\mathcal{A}$. We quantify this with $E_c = P_c^{(\mathrm{d})}/P_c^{(\mathrm{s})}$, the probability of configuration $c \in \{\mathcal{S},\mathcal{A}\}$ around a dopant (d) with four singly occupied neighbors divided by that around a singly occupied site (s). We observe that $E_\mathcal{S}/E_\mathcal{A}$ is larger around a doublon than around a hole at every doping (Fig.~\ref{fig:3}F). Across a single doublon, the correlation is reversed already at the lowest doping, whereas the bulk correlation changes sign only at $\delta_0$, consistent with phase slips that accumulate with the doublon density. Configuration $\mathcal{S}$ is the smallest building block of an antiphase domain wall, and the dressing of a single doublon is thus compatible with a local precursor of the stripes found in numerical studies on the corresponding doping side of the $t$--$t^\prime$ model \cite{huang2018,jiang2019}.

\section*{Two dopants}

Pairs and stripes are both built from interacting dopants \cite{hirthe2023,bourgund2025}. Two-dopant calculations find a compact pair with a singlet on the diagonal of a shared plaquette \cite{white1997,blatz2025}, and diagonal tunneling shifts weight toward or away from this configuration \cite{white1999,blatz2025}. We probe the spin environment shared by two dopants by conditioning on them at $\mathbf{r}_0\pm\mathbf{R}/2$,
\begin{equation}
  \begin{split}
  C^{(4)}_{\mathbf{R}}(\mathbf{r}_0,\mathbf{r},\mathbf{d}) ={}& 4\frac{\langle \hat n^{\mathrm d}_{\mathbf{r}_0+\mathbf{R}/2}\hat n^{\mathrm d}_{\mathbf{r}_0-\mathbf{R}/2}\hat S^z_{\mathbf{r}_0+\mathbf{r}+\mathbf{d}/2}\hat S^z_{\mathbf{r}_0+\mathbf{r}-\mathbf{d}/2}\rangle}{\langle \hat n^{\mathrm d}_{\mathbf{r}_0+\mathbf{R}/2}\hat n^{\mathrm d}_{\mathbf{r}_0-\mathbf{R}/2}\rangle}\\
  &- C^{(2)}(\mathbf{r}_0+\mathbf{r},\mathbf{d}),
  \end{split}
  \label{eq:c4}
\end{equation}
the analog of Eq.~\ref{eq:c3} with the single-dopant projector replaced by the pair projector. Here $\mathbf{R}$ is the displacement between the two dopants, along an axis or a diagonal, and $\mathbf{r}$ is measured from their midpoint $\mathbf{r}_0$. We denote by $C^{(4)}_{\mathbf{R}}(\mathbf{r},\mathbf{d})$ the average over the pair positions $\mathbf{r}_0$ in the analysis region, weighted by the pair density $\langle \hat n^{\mathrm d}_{\mathbf{r}_0+\mathbf{R}/2}\hat n^{\mathrm d}_{\mathbf{r}_0-\mathbf{R}/2}\rangle$. This correlator contains the dressing of each dopant as well as any joint response of the pair.

Guided by the doped $t$--$J$ model, we focus on two configurations. In this model, two holes are bound in the ground state. On a minimal $2\times2$ plaquette, they resonate between the axial configuration, with the holes on adjacent sites, and the diagonal configuration, with the holes on opposite corners, while the two remaining spins form a singlet \cite{white1997} (Fig.~\ref{fig:4}, A and B, center). With diagonal tunneling, the triangular loops of the two dopants share the nearest-neighbor bond opposite the pair in the axial configuration and the diagonal bond connecting the two remaining sites in the diagonal configuration. Because $t^\prime$ acts along both diagonals, this holds for either diagonal of the plaquette. On this shared bond, the singlet preferences of two holes are expected to reinforce each other, so that their dressings can merge into a compact plaquette texture as the holes move together \cite{zhang2026d}. The triplet preferences of two doublons, in contrast, oppose a singlet on the shared bond and leave the doublons individually dressed.

For two holes occupying opposite corners of a plaquette, we observe the strongest shift toward antiparallel alignment on the diagonal bond connecting the two remaining sites (Fig.~\ref{fig:4}A, bottom). For two doublons in the same configuration, the shift of this bridging bond is markedly smaller over the whole doping range (Fig.~\ref{fig:4}, B and D). For adjacent dopants, the bonds opposite the pair are likewise more antiparallel around two holes than around two doublons at every doping (Fig.~\ref{fig:4}, A to C). The two-hole texture is concentrated within the shared plaquettes, whereas the two-doublon maps retain the square of weakened antiferromagnetic correlations around each individual doublon.

The measured textures are consistent with $t$--$t^\prime$--$J$ calculations, in which $t^\prime>0$, the case of our holes, turns stripes into tightly bound hole pairs, whereas for $t^\prime<0$, which maps onto our doublons, the dopants remain unbound quasiparticles \cite{white1999,blatz2025}. They also agree with the expectation that the singlet preferences of two holes reinforce each other on the shared bond.

\section*{Discussion}

Our measurements identify a microscopic route by which diagonal tunneling distinguishes the two sides of a doped Mott insulator. Through the motion of the dopants rather than through exchange, it brings kinetic magnetism, so far observed on triangular lattices with a frustrated antiferromagnet \cite{lebrat2024,prichard2024}, into competition with the superexchange of the square lattice. The resulting bond-resolved differences are consistent with finite-temperature tensor-network calculations and provide a microscopic benchmark for numerical studies of the doped $t$--$t^\prime$ Hubbard model. The real-space geometry of the single-dopant dressing may also carry information about the momentum-space properties of the polarons, such as how their dispersion evolves between the nodal and antinodal regions \cite{kane1989,bala1995,xiang1996,tohyama2004}. Momentum-resolved measurements could test this connection \cite{brown2020}.

Together with the background correlations, the single- and two-dopant textures exhibit local correlation patterns consistent with precursors of stripes and local pairs, two low-temperature states of the two-dimensional Hubbard model that have not yet been observed experimentally. We find these precursors at temperatures above those at which the corresponding states are expected to form. The local spin configuration around individual doublons resembles a segment of an antiphase domain wall. Two holes on a plaquette instead share a bond shifted toward antiparallel alignment, a compact configuration compatible with local pairing \cite{white1997,blomquist2021,blatz2025,zhang2026d}. This hole-side pattern suggests a stronger local pairing tendency for holes than for doublons in our lattice \cite{white1999,zhang2026d}, consistent with calculations finding stronger pairing on this side \cite{jiang2021,qu2024,wang2025,li2026}. Plaquette and sign-structure arguments associate this configuration with $d$-wave symmetry \cite{white1999,zhao2022,lu2024a}. Whether stronger local pairing leads to stronger long-range $d$-wave superconductivity, however, remains an open question \cite{jiang2024,xu2024,li2026,chen2026}. Determining the symmetry of a pair will require phase-sensitive measurements, because local spin correlations are insensitive to the pair phase.

A natural next step is to follow these local structures to lower temperatures, with $T/t \approx 0.1$ and below within reach \cite{xu2025a}. At such temperatures, correlators involving three or more dopants could reveal how the single- and two-dopant patterns build up into collective states such as stripes and $d$-wave superconductivity, for which diagonal tunneling is expected to be a decisive tuning parameter \cite{huang2018,jiang2021,xu2024}. Through the particle--hole mapping, the doublon and hole sides of our system correspond to the hole- and electron-doped sides of the cuprates in their single-band description \cite{tohyama1994,armitage2010}. Doublons disrupt the antiferromagnet more strongly than holes, in line with the cuprates, where hole doping suppresses antiferromagnetism faster than electron doping \cite{lee2006,armitage2010}. The stronger shared-bond texture, however, lies on the electron-doped side, a contrast that remains to be reconciled with single-band descriptions of the cuprates \cite{xu2024}. With $t^\prime$ as a continuously tunable parameter, quantum simulation of the $t$--$t^\prime$ Hubbard model can test directly how diagonal tunneling shifts the balance between antiferromagnetism, stripes, and pairing on the two sides of the cuprate phase diagram.

\section*{Acknowledgments}
We thank Annabelle Bohrdt, Jan von Delft, Eugene Demler, Fabian Grusdt, Hannah Lange, Dai-Wei Qu, and Bo Xiao for discussions, and Timon Hilker and Janet
Qesja for early contributions to this work. We also appreciate discussions with Qiaoyi Li and
Wei Li, who shared preliminary tanTRG results and whose tensor-network packages FiniteMPS.jl
and FiniteLattices.jl \cite{finitemps} we used for the finite-temperature calculations.

\textbf{Funding:} This work was supported by the Max Planck Society (MPG), the German
Federal Ministry of Research, Technology and Space (BMFTR Grant No.~13N15890, FermiQP),
Germany's Excellence Strategy (EXC-2111-390814868), and the Horizon Europe program
HORIZON-CL4-2022-QUANTUM-02-SGA (Project No.~101113690, PASQuans2.1).

\textbf{Author contributions:} L.Q. conceived the study and led the project. L.Q., R.G., L.M.,
and A.v.H. built the experimental setup. L.Q., R.G., and L.M. performed the experiments and analyzed the data. L.Q. performed the tanTRG calculations
and R.G. the determinant quantum Monte Carlo (DQMC) calculations. L.Q., R.G., I.B., and P.M.P. wrote the manuscript with input from all
authors. T.F., I.B., and P.M.P. supervised the project. All authors worked on the interpretation of
the data.

\textbf{Competing interests:} The authors declare they have no competing interests.

\textbf{Data, code, and materials availability:} All data needed to evaluate the conclusions are
present in the paper and the supplementary materials. The source data of all figures will be
made publicly available upon publication. The finite-temperature
calculations used the open-source package FiniteMPS.jl \cite{finitemps}. No physical materials were
generated in this work.

\bibliography{reference}

\clearpage
\renewcommand{\thefigure}{S\arabic{figure}}
\renewcommand{\thetable}{S\arabic{table}}
\renewcommand{\theequation}{S\arabic{equation}}
\renewcommand{\theHfigure}{S\arabic{figure}}
\renewcommand{\theHtable}{S\arabic{table}}
\renewcommand{\theHequation}{S\arabic{equation}}
\setcounter{figure}{0}
\setcounter{table}{0}
\setcounter{equation}{0}

\section*{Materials and Methods}

\subsection*{Tunable optical lattice}
\begin{figure*}[tb]
  \centering
  \includegraphics[width=\linewidth]{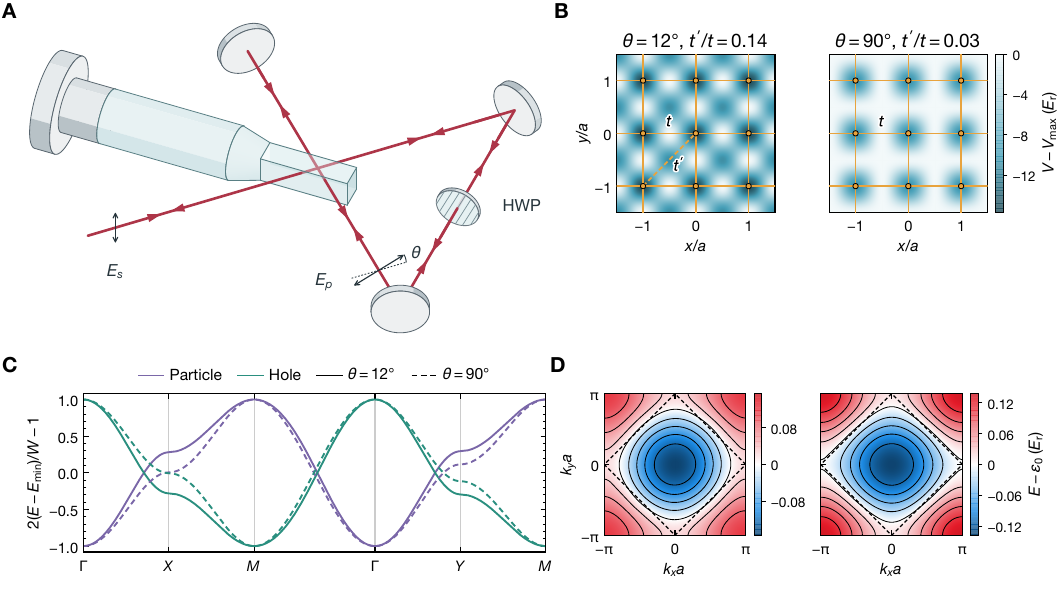}
    \caption{\textbf{Tunable bow-tie lattice.} (\textbf{A}) Schematic of the beam path. The lattice beam passes through the glass cell four times, folded by two mirrors and returned by the retroreflecting mirror. The input beam is s-polarized ($E_\mathrm{s}$), and a half-wave plate (HWP) between the first and second pass sets the polarization of the second pass at an angle $\theta$ to the p direction ($E_\mathrm{p}$). (\textbf{B}) In-plane potential $V(x,y) - V_\mathrm{max}$ of the main lattice ($\theta = 12^\circ$, 0.13~W, $V_0 = 16.4\,E_\mathrm{r}$) and of the control lattice ($\theta = 90^\circ$, 0.07~W, $V_0 = 8.8\,E_\mathrm{r}$), from Eq.~\ref{eq:potential} without additional pass attenuation ($f_2 = f_3 = f_4 = 1$), on a common color scale. Orange, the square lattice of the lowest band: sites (dots) at integer $x/a$ and $y/a$, joined by nearest-neighbor bonds ($t$). Dashed, a diagonal bond ($t'$) of the main lattice. (\textbf{C}) Particle band $E(\mathbf{k})$ (purple) and hole band $-E(\mathbf{k})$ (green) along $\Gamma$--$X$--$M$--$\Gamma$--$Y$--$M$, for the main (solid) and the control lattice (dashed), each rescaled linearly onto $[-1, 1]$. In contrast to a pure nearest-neighbor band, the two curves do not meet at $X$ or $Y$, where their separation is set mainly by $t^\prime$. (\textbf{D}) Lowest band $E(\mathbf{k}) - \varepsilon_0$ of the main (left) and the control lattice (right) over the Brillouin zone, with $\varepsilon_0$ the zone average (the on-site energy). Solid lines, equal-energy contours, evenly spaced and symmetric about $\varepsilon_0$. Dashed line, $X = (\pi, 0)$ to $Y = (0, \pi)$, the half-filling Fermi surface of a pure nearest-neighbor band. The bands in (C) and (D) use the calibrated attenuation factors.}
  \label{fig:s-bandstructure}
\end{figure*}

The in-plane optical lattice is created from a single-frequency 1064~nm laser, which delivers up to 80~W of power to the glass cell and is focused to a waist of 60~$\mu$m. The maximum lattice depth we achieve is around 7~mK, or $10\,000\,E_\mathrm{r}$, made possible via fourfold interference in a bow-tie configuration (Fig.~\ref{fig:s-bandstructure}A). The recoil energy of the lattice with spacing $a=752\,\mathrm{nm}$ is defined as $E_\mathrm{r}=\frac{h^2}{8ma^2}\approx h\times14.65\,\mathrm{kHz}$.
A motorized half-wave plate between the first and second pass makes the polarization angle of the second pass tunable. We define $\theta$ as the polarization angle of the second pass with respect to horizontal (p) polarization. The total intensity at the crossing point is $I \propto |E_\mathrm{s}|^{2} + |E_\mathrm{p}|^{2}$, with the s- and p-polarized terms given by
\begin{align}
  E_\mathrm{s}(\boldsymbol{r}) = &A_{1}e^{i\tilde{k}(x+y)} + A_{4}e^{-i\tilde{k}(x+y)}\nonumber\\
                 &+ A_{2}e^{i\tilde{k}(x-y)} + A_{3}e^{-i\tilde{k}(x-y)}, \nonumber\\
  E_\mathrm{p}(\boldsymbol{r}) = &\Aap e^{i\tilde{k}(x-y)} + \Abp e^{-i\tilde{k}(x-y)},
\end{align}
where $\tilde{k} \equiv k_\mathrm{L}/\sqrt{2} = \pi/a$ and lattice constant $a = \lambda/\sqrt2 \approx 752\,\mathrm{nm}$. Here, $A_{i}$ are the field amplitudes of the four passes, which can be expressed as

\begin{equation}
\begin{aligned}
  &A_{1} = 1, & &A_{2} = f_2\,t_\mathrm{s}^{2}\sin\theta, \\
  &A_{3} = f_3\,r\,t_\mathrm{s}^{4}\sin\theta, &
  &A_{4} = f_4\,r\,t_\mathrm{s}^{2}\bigl(t_\mathrm{s}^{4}\sin^{2}\theta+t_\mathrm{p}^{4}\cos^{2}\theta\bigr), \\
  &A_{2\mathrm{p}} = f_2\,t_\mathrm{s}t_\mathrm{p}\cos\theta, & &A_{3\mathrm{p}} = f_3\,r\,t_\mathrm{s}t_\mathrm{p}^{3}\cos\theta ,
\end{aligned}
\label{eq:amps}
\end{equation}
where $t_\mathrm{s}$ and $t_\mathrm{p}$ account for the finite transmission of the uncoated glass cell surfaces and $r$ encodes the finite reflectivity of the retroreflecting mirror. The glass cell is made from SK-1300 (Ohara Corp) with a refractive index $n (1064\,\mathrm{nm}) = 1.4498 $. The angle of incidence of the lattice beams is $45^\circ$, such that $t_\mathrm{s}=0.920\pm0.003$ and $t_\mathrm{p}=0.994\pm0.001$ (these are amplitude transmission factors for one pass through a cell wall). The p-polarized component that survives on the returning beam is orthogonal to all other fields, so it adds only a uniform offset and is dropped. The factors $f_2$, $f_3$ and $f_4$ describe any further attenuation of the second, third and fourth pass, from clipping, imperfect mode matching or the optics between the passes. They are not known a priori and are determined, together with the power-to-depth conversion, by the modulation spectroscopy described in \emph{Calibrations}.

For $f_2 = f_3 = f_4 = 1$ we define a polarization-weighted loss factor, $\Sfac(\theta) \;\equiv\; \tsl^{4}\sin^{2}\theta + \tpl^{4}\cos^{2}\theta$, and express the lattice potential as
\begin{align}
  \frac{V(x,y)}{V_0}= {}&
      -\tfrac{1}{2}\,r\,\tsl^{4}\sin\theta\,\bigl(1+\Sfac\bigr)\cos^{2}\tilde{k}x\nonumber\\
      &-\tfrac{1}{2}\,\tsl^{2}\sin\theta\,\bigl(1+r^{2}\tsl^{4}\Sfac\bigr)\cos^{2}\tilde{k}y \nonumber\\[3pt]
    &-\tfrac{1}{2}\,r\,\tsl^{2}\Sfac\,\cos 2\tilde{k} x\,\cos 2\tilde{k} y \nonumber \\
     &+ \frac{V_{\mathrm{const}}}{V_0},
    \label{eq:potential}
\end{align}
where $V_0$ is defined by $V(\mathbf r) = -\tfrac{V_0}{8}\,\bigl(|E_\mathrm{s}(\mathbf r)|^2 + |E_\mathrm{p}(\mathbf r)|^2\bigr)$, with all field amplitudes normalized to the first-pass amplitude ($A_1 = 1$). For a lossless lattice, $V_0$ equals the peak-to-valley lattice depth at $\theta = 0$. We quote all in-plane depths in this convention. For general $f_i$, the potential follows in the same way from Eq.~\ref{eq:amps}. All calculations below use this general form. The working point of the experiment, a lattice power of 0.13~W at $\theta = 12^\circ$, corresponds to $V_0 = 16.4\,E_\mathrm{r}$, while losses reduce the actual peak-to-valley modulation there to $13.7\,E_\mathrm{r}$. For a polarization angle of $\theta = 0$, the second pass does not interfere with the first, and the potential reduces to the sum of two independent one-dimensional lattices along $x \pm y$.

\subsubsection*{Band structure and tunneling amplitudes}
We compute the energy of our lattice bands shown in Fig.~\ref{fig:s-bandstructure} by diagonalizing $H = \mathbf{p}^2/2m + V(\mathbf{r})$ in the plane-wave basis $\mathbf{q}+\mathbf{G}$, $\mathbf{G} = (2\pi/a)(m,n)$, $|m|,|n| \le 5$. The potential $V$ is that of Eq.~\ref{eq:potential}, with its parameters calibrated by modulation spectroscopy (see \emph{Calibrations}). The tunneling amplitudes follow without a fit from the Fourier transform of the lowest band on a uniform $24\times24$ grid of the Brillouin zone, $E(\mathbf{k}) = \varepsilon_0 - \sum_{\mathbf{R}\neq 0} t_{\mathbf{R}}\cos(\mathbf{k}\cdot\mathbf{R})$. Doubling the grid or raising the cutoff to $|m|,|n| \le 7$ leaves $t$ and $t'/t$ unchanged to six digits. At the working point we find $t = 0.0348\,E_\mathrm{r}$ (510~Hz) and $t'/t = 0.140$ for $\theta = 12^\circ$, and $t = 0.0340\,E_\mathrm{r}$ (498~Hz) and $t'/t = 0.030$ for the control lattice ($\theta = 90^\circ$ at 0.07~W). Without additional pass attenuation ($f_2 = f_3 = f_4 = 1$), the standing waves along the two lattice diagonals, $x+y$ and $x-y$, have equal contrast, $A_1A_4 = A_2A_3 + \Aap\Abp$, for any $t_\mathrm{s}$, $t_\mathrm{p}$ and $r$, so that $t'_+ = t'_-$.

\subsubsection*{Accessible tunneling amplitudes}
\begin{figure}[tb]
  \centering
  \includegraphics[width=\columnwidth]{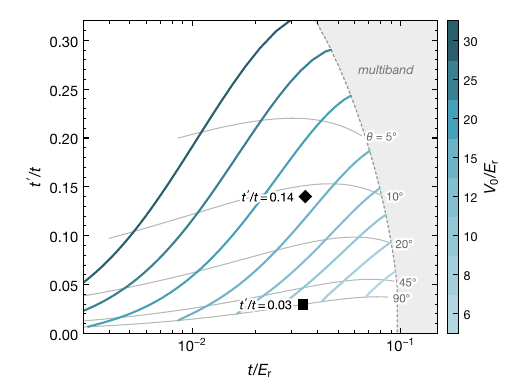}  \caption{\textbf{Accessible tunneling amplitudes.} Diagonal tunneling $t'/t$ (mean of the two diagonals) against the nearest-neighbor tunneling $t$ in units of the recoil energy (see \emph{Calibrations}). Each colored line is a specific lattice depth $V_0$ (color bar), along which $\theta$ decreases from $90^\circ$ (lower left end) toward small angles. Thin gray lines join equal angles. In the shaded region, beyond the dashed line, the gap to the second band is below twice the width of the lowest band, and a single-band description becomes inaccurate. The diamond marks the setting of the main lattice, $t'/t = 0.14$, $\theta = 12^\circ$, $V_0 = 16.4\,E_\mathrm{r}$, and the square that of the control lattice, $t'/t = 0.03$, $\theta = 90^\circ$, $V_0 = 8.8\,E_\mathrm{r}$.}
  \label{fig:s-tunability}
\end{figure}

Figure~\ref{fig:s-tunability} shows the tunneling amplitudes of the lowest band based on the lattice model calibrated by modulation spectroscopy (see \emph{Calibrations}).
Toward $\theta = 0$, the potential develops minima at the plaquette centers that approach the depth of the lattice sites, so the gap to the second band closes and the single-band description no longer applies.

\subsection*{Experimental setup}
\subsubsection*{State preparation}

We prepare a spin-balanced mixture of the two lowest hyperfine states ($|1\rangle$ and $|2\rangle$) of \textsuperscript{6}Li and evaporatively cool inside an optical dipole trap with a wavelength of 1070~nm. The dipole trap beam is highly elliptical with Gaussian waists 4~$\mu$m $\times$ 100~$\mu$m along the vertical and horizontal directions, respectively. Due to the short Rayleigh range, a single beam is enough to create strong confinement along all three spatial directions. Upon reaching degeneracy, the cloud is loaded into a single layer of a vertical superlattice created by shallow-angle interference between two bichromatic laser beams at 1064~nm and 532~nm. To populate a single layer, the atoms are first loaded into the longer-wavelength lattice, which has a lattice constant of 6~$\mu$m. Afterwards, the atoms are transferred to the 532-nm lattice, with a lattice constant of 3~$\mu$m and a vertical trap frequency of $\omega_z = 2\pi\times(26.2 \pm 0.5)\,\mathrm{kHz}$, which we calibrate by modulation spectroscopy (see \emph{Calibrations}). Horizontal confinement at this stage is provided by a red-detuned laser beam propagating along the vertical direction through our high-numerical-aperture (NA) objective. In a final step of evaporation, we apply an in-plane magnetic field gradient while lowering the trap depth. After the evaporation, the through-objective trap is ramped down while the tunable optical lattice is ramped up over $50\,\mathrm{ms}$ to reach the target Hubbard parameters.

\subsubsection*{Potential shaping and doping control}

\begin{figure*}[tb]
  \centering
  \includegraphics[width=\linewidth]{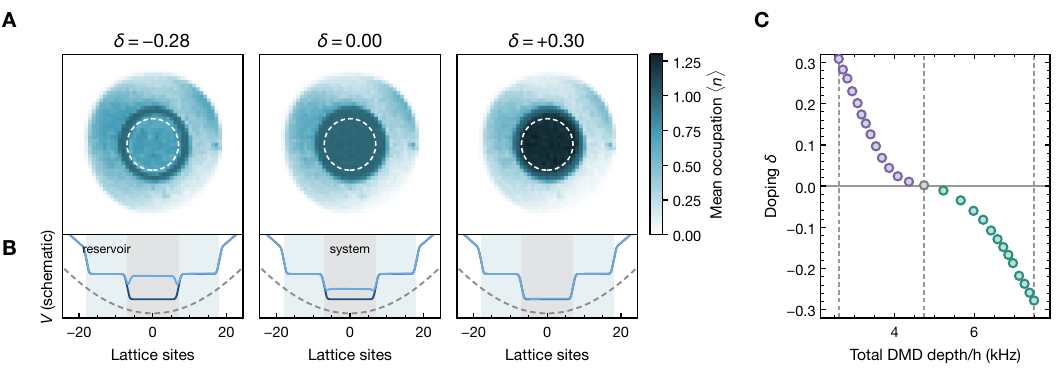}
  \caption{\textbf{Reservoir engineering and chemical potential scan.} (\textbf{A}) Mean site occupation $\langle n\rangle$, not corrected for detection, at three DMD1 depths, with the doping $\delta$ of the system region given above each map. Each image is an average over about 910 snapshots. The dashed circle marks the region in which the doping is evaluated. (\textbf{B}) Schematic cut through the potential along $x$ (not to scale). Gray dashed: the lattice envelope alone. Dark blue: lattice plus DMD0, which flattens the lattice curvature in the central region and separates the central system ($|\mathbf{r}| < 7$ sites) from the reservoir region ($7 \le |\mathbf{r}| \le 18$ sites), and forms a wall beyond it. Light blue: sum of all three potentials (lattice, DMD0, DMD1) at the corresponding DMD1 depth. As DMD1 raises the system toward the reservoir level, atoms move out into the reservoir and the system goes from doublon- to hole-doped. (\textbf{C}) Doping $\delta$ inside the analysis region used in the main text against the total AC Stark shift from both DMDs. The doping is computed from densities corrected for detection losses, with $f = 0.98$ and $\eta = 0.08$ (Fig.~\ref{fig:s-doublonloss}). Varying $\eta$ by its uncertainty $\pm 0.02$ shifts the doping by less than the marker size. Dashed lines: the DMD depths of the three columns of (A). Statistical errors are smaller than the markers.}
  \label{fig:s-reservoir}
\end{figure*}

Following the approach described in \cite{mazurenko2017}, we use two digital micromirror devices (DMDs) to compensate the harmonic confinement of the lattice beams and to separate the atoms into system and reservoir regions. The first DMD (DMD0) supplies a constant potential that ensures a flat density inside the system and reservoir, and the second DMD (DMD1) adds a tunable offset to the system region. Decreasing the second DMD's intensity moves the system region from hole to doublon doping, as shown in Fig.~\ref{fig:s-reservoir}.

\subsubsection*{Spin- and charge-resolved imaging}

Spin- and charge-resolved imaging is achieved via Raman sideband cooling and a high-resolution objective ($\mathrm{NA}=0.65$). First, we ramp up the lattice depth to $60 E_\mathrm{r}$ within 0.5~ms to freeze out the tunneling, and turn the half-wave plate such that the second pass is fully s-polarized ($\theta=90^\circ$), which provides the largest possible lattice depth. We then apply a vertical magnetic field gradient of 60~G/cm, which displaces the two hyperfine states in opposite directions. Two tightly focused dipole traps with a vertical spacing of 15~$\mu$m are ramped up, such that each spin species is captured by one of the two traps. The two dipole traps are generated by two radio-frequency (RF) tones supplied to an acousto-optical deflector in the beam path. Before imaging, the separation between the two dipole traps is increased to 40~$\mu$m by ramping the RF frequencies. The separation is much larger than the depth of focus of the high-NA objective ($<$1~$\mu$m), such that only one layer is in focus at a time.

Each layer is imaged for 160~ms, with a 100~ms gap between the two layers. During this gap a closed-loop piezo stage moves the objective by 40~$\mu$m to bring the second layer into focus. The light from the atoms is imaged with a magnification of 34 onto a qCMOS camera (ORCA-Quest). Site occupations are reconstructed by Wiener deconvolution~\cite{parsons2016}, and each site is classified as occupied or empty by one fixed threshold per spin image, placed at the minimum of the bimodal histogram of site counts.

Loss and hopping probabilities are measured by two consecutive exposures of the same layer. We define the loss probability $P_{\mathrm{loss}}$ as the difference between the number of atoms detected in the first and second exposures, normalized to the number of atoms in the first exposure. We measure $1-P_{\mathrm{loss}}=96.3\,\%$ for the first-imaged layer (spin-$\uparrow$) and $99.1\,\%$ for the second-imaged layer (spin-$\downarrow$). The first-imaged layer acquires an error of $\epsilon_{\uparrow} = P_{\mathrm{loss}}/2$, whereas the second-imaged layer acquires $\epsilon_{\downarrow} = 3P_{\mathrm{loss}}/2$, assuming that loss is linear in time and that an atom is detected if it survives for half of its exposure window. We thus find loss errors of $\epsilon_{\uparrow} = 1.85\,\%$ and $\epsilon_{\downarrow}=1.35\,\%$. Additional processes that contribute to the total detection error are hopping events between lattice sites and transfer of atoms between the two layers. Averaged over both layers, we estimate these processes at about $1.5\,\%$. They are included in an extended detection model (see \emph{Limitations of the detection model}), which also accounts for the recombination of about $30\,\%$ of the virtual doublon--hole pairs during the freezing ramp of the lattice~\cite{kale2022}.

\subsubsection*{Data selection and binning}
We take data in two lattice configurations: the main lattice, with $t'/t = 0.14$, which provides all data in the main text, and a control lattice with a much smaller $t'/t = 0.03$ at nearly the same $t$ and $U/t$ (Table~\ref{tab:s-params}). We exclude snapshots with visibly defocused images and those in which the magnetization of the full frame exceeds $|m| = 0.05$. Figure~2 and the thermometry use one data point per setting of the chemical potential (DMD1 depth).
For Figs.~3 and 4, the snapshots of each lattice taken away from half filling are pooled and regrouped into doping bins of width $0.04$ by their detection-corrected doping in a disk of radius $7$ sites. At half filling, we instead use the snapshots of the settings of the chemical potential (DMD1 depth) closest to $\delta = 0$, since regrouping by the doping of individual snapshots would mix in snapshots from neighboring settings and weaken the half-filling correlations. Table~\ref{tab:s-data} lists the number of snapshots in each bin, and Table~\ref{tab:s-dopants} the number of dopants and dopant pairs. Unless stated otherwise, all quantities are evaluated in the central disk of radius $6.5$ sites, the region of interest (ROI), and corrected for detection errors (see \emph{Detection model and correction}), and statistical errors of the experimental data are standard errors from 300 bootstrap resamples over snapshots.

\begin{table}
  \centering
  \caption{\textbf{Statistics of the doping bins.} Number of snapshots in each doping bin of width $0.04$, centered at $\delta_\mathrm{bin}$, for the main lattice ($t'/t = 0.14$) and the control lattice ($t'/t = 0.03$). The numbers count the snapshots that pass the filters described in the text. We collect more snapshots at low doping to detect a similar number of dopants across the doping range. A dash marks a bin without data.}
  \label{tab:s-data}
  \renewcommand{\arraystretch}{1.15}
  \setlength{\tabcolsep}{6pt}
  \begin{tabular}{rrr}
\toprule
$\delta_\mathrm{bin}$ & $t'/t = 0.14$ & $t'/t = 0.03$ \\
\midrule
$-0.36$ & 266 & -- \\
$-0.32$ & 612 & -- \\
$-0.28$ & 904 & 692 \\
$-0.24$ & 1107 & 1008 \\
$-0.20$ & 1457 & -- \\
$-0.16$ & 1773 & 1349 \\
$-0.12$ & 2732 & 1986 \\
$-0.08$ & 6180 & 3215 \\
$-0.04$ & 8920 & 4672 \\
$0.00$ & 3624 & 431 \\
$0.04$ & 5053 & 3532 \\
$0.08$ & 7238 & 3468 \\
$0.12$ & 3383 & 4229 \\
$0.16$ & 1821 & 661 \\
$0.20$ & 914 & 1029 \\
$0.24$ & 1801 & -- \\
$0.28$ & 902 & 681 \\
$0.32$ & 905 & 688 \\
\midrule
Total & 49592 & 27641 \\
\bottomrule
  \end{tabular}
\end{table}

\begin{table*}
  \centering
  \caption{\textbf{Dopants and dopant pairs in the doping bins.} Number of dopants (holes for $\delta_\mathrm{bin} < 0$, doublons for $\delta_\mathrm{bin} > 0$), of axial pairs (nearest neighbors, both orientations) and of diagonal pairs (both diagonals) in the analysis region, summed over the snapshots of each doping bin of Table~\ref{tab:s-data}. The counts use the detection weights of Eqs.~\ref{eq:weight} and \ref{eq:pairweight} and therefore give the number of true dopants and dopant pairs that enter the conditioned correlators. At half filling, both holes (h) and doublons (d) are given. A dash marks a bin without data.}
  \label{tab:s-dopants}
  \renewcommand{\arraystretch}{1.15}
  \setlength{\tabcolsep}{6pt}
  \begin{tabular}{rrrrrrr}
\toprule
 & \multicolumn{3}{c}{$t'/t = 0.14$} & \multicolumn{3}{c}{$t'/t = 0.03$} \\
\cmidrule(lr){2-4} \cmidrule(lr){5-7}
$\delta_\mathrm{bin}$ & dopants & axial pairs & diagonal pairs & dopants & axial pairs & diagonal pairs \\
\midrule
$-0.36$ & 13422 & 7823 & 8838 & -- & -- & -- \\
$-0.32$ & 27455 & 13545 & 15941 & -- & -- & -- \\
$-0.28$ & 35118 & 14527 & 17425 & 26584 & 11291 & 13287 \\
$-0.24$ & 36549 & 12414 & 15172 & 32470 & 11003 & 13363 \\
$-0.20$ & 39575 & 11164 & 13402 & -- & -- & -- \\
$-0.16$ & 39772 & 8957 & 11205 & 32249 & 7912 & 9610 \\
$-0.12$ & 49041 & 8982 & 11023 & 34154 & 5781 & 7137 \\
$-0.08$ & 81679 & 11416 & 13503 & 43593 & 6004 & 7223 \\
$-0.04$ & 62129 & 5161 & 5967 & 41847 & 3577 & 4631 \\
$0.00$ (h) & 11698 & 582 & 724 & 1691 & 49 & 95 \\
$0.00$ (d) & 14400 & 757 & 821 & 1648 & 73 & 70 \\
$0.04$ & 39492 & 3637 & 4139 & 32642 & 3309 & 3926 \\
$0.08$ & 93661 & 13371 & 15352 & 43998 & 6007 & 7368 \\
$0.12$ & 60167 & 11198 & 13546 & 74534 & 13612 & 16275 \\
$0.16$ & 41549 & 9581 & 11887 & 14230 & 3074 & 3888 \\
$0.20$ & 24871 & 7016 & 8612 & 28847 & 8641 & 10284 \\
$0.24$ & 59150 & 20311 & 24878 & -- & -- & -- \\
$0.28$ & 33717 & 13464 & 16474 & 23866 & 9105 & 10817 \\
$0.32$ & 36634 & 16332 & 19823 & 27850 & 12754 & 14830 \\
\bottomrule
  \end{tabular}
\end{table*}

\subsection*{Calibrations}

\subsubsection*{Tunneling amplitudes}

\begin{figure*}[tb]
  \centering
  \includegraphics[width=\linewidth]{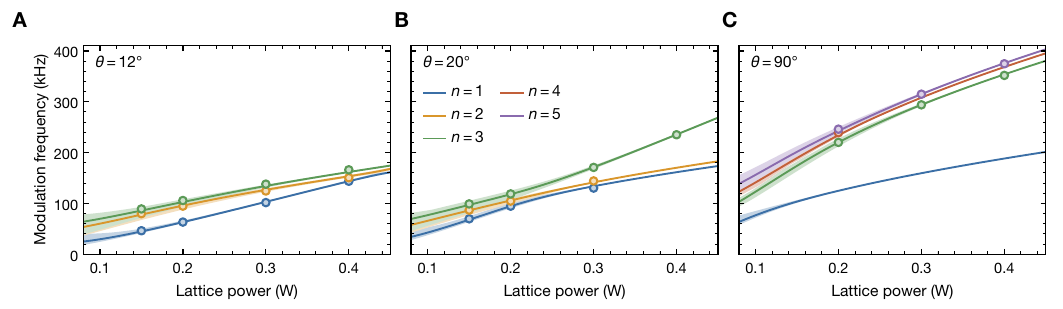}
  \caption{\textbf{Lattice modulation spectroscopy.} Centers of the loss dips in the amplitude-modulation spectra (circles) against lattice power, at polarization angles $\theta = 12^\circ$ (\textbf{A}), $20^\circ$ (\textbf{B}) and $90^\circ$ (\textbf{C}). Lines are the zone-averaged vertical transition frequencies $E_n(\mathbf{q}) - E_0(\mathbf{q})$ from the lowest band to band $n$, computed for the bow-tie lattice at the fitted parameter set. The shaded bands span the range of $E_n(\mathbf{q}) - E_0(\mathbf{q})$ over the Brillouin zone. Each dip is colored by the band it is assigned to. Error bars are the uncertainties assigned to the dip centers.}
  \label{fig:s-modspec}
\end{figure*}

We calibrate the lattice potential by amplitude-modulation spectroscopy, using a weak sinusoidal modulation of the lattice power. The modulation drives interband transitions at frequencies $E_n(\mathbf{q}) - E_0(\mathbf{q})$, which appear as loss features in the atom number after the modulation. We record spectra at three settings of the polarization angle, $\theta = 12^\circ$, $20^\circ$ and $90^\circ$, and at lattice powers between 0.15~W and 0.4~W (Fig.~\ref{fig:s-modspec}). The spectra are compared with the plane-wave band structure of the potential in Eq.~\ref{eq:potential} (see \emph{Band structure and tunneling amplitudes}). One parameter set describes the modulation spectra at all three angles ($V_0/P = 126\,E_\mathrm{r}/\mathrm{W}$, $f_2 = 1.00$, $f_3 = 0.81$ and $f_4 = 0.92$). Table~\ref{tab:s-params} lists the calibrated tunneling amplitudes for the working points of the main lattice and the control lattice. The two diagonal tunnelings differ because $f_3 \neq f_4$.

The uncertainties in Table~\ref{tab:s-params} combine three contributions in quadrature: the statistical error of the modulation-spectroscopy fit, the spread of $t$ and $t'/t$ among fits of equal quality, which span $V_0 \approx 14$ to $25\,E_\mathrm{r}$, and the difference from a fit without a bound on $t'_+/t'_-$. That fit shows that the spectra fix the mean diagonal tunneling but not $t'_+/t'_-$.

\subsubsection*{Vertical confinement}
The depth and trap frequency of the vertical lattice ($a_z = 3.0\,\mathrm{\mu m}$, $E_{\mathrm{r},z}/h = 921\,\mathrm{Hz}$) are calibrated by amplitude-modulation spectroscopy at a power of 1~W. Scaling the depth linearly to the operating power of 3.5~W gives a depth $V_z = 201\,E_{\mathrm{r},z}$ and a harmonic frequency $\omega_z/2\pi = 26.2\,\mathrm{kHz}$. The uncertainties, about $4\,\%$ in $V_z$ and 0.5~kHz in $\omega_z/2\pi$, come from the saturation and the drive-dependent shift of the loss dip.

\subsubsection*{On-site interaction}
We measure $U$ by amplitude-modulation spectroscopy of the in-plane lattice in its fully interfering configuration ($\theta = 90^\circ$, 0.15~W). Modulation at $h\nu \approx U$ creates doublon--hole pairs, and since doubly occupied sites appear empty in the images due to parity projection, the resonance shows up as a reduction in the detected atom number. Loss spectra at six fields between 600~G and 650~G, each fitted with an inverted Lorentzian, follow the expected linear dependence on the scattering length $a_{12}$~\cite{Zurn2013} up to $a_{12} \approx 600\,a_0$, with $a_0$ the Bohr radius. At 620~G ($a_{12} = 512\,a_0$), we find $U/h = (8.58 \pm 0.07)\,\mathrm{kHz}$. The measured value lies within $3\,\%$ of the first-order expression $U = (4\pi\hbar^2 a_{12}/m)\int|w_{xy}|^4\,\mathrm d^2r\int|w_z|^4\,\mathrm dz$, evaluated with the Wannier functions of the calibrated in-plane potential and vertical lattice. Table~\ref{tab:s-params} gives $U$ calculated in the same way for the main (616~G) and control (620~G) data. The uncertainty of $U$ is systematic and combines in quadrature the deviation between calculated and measured values ($3\,\%$) and the uncertainty of the vertical depth ($1\,\%$).

\begin{table}
  \centering
  \caption{\textbf{Hubbard parameters of the two lattices.} Main lattice ($t'/t = 0.14$): in-plane lattice at 0.13~W and $\theta = 12^\circ$, magnetic field at 616~G. Control lattice ($t'/t = 0.03$): 0.07~W and $\theta = 90^\circ$, magnetic field at 620~G. Both with the vertical lattice at 3.5~W. $t^\prime_\pm$, tunneling along the two diagonals; $t^{\prime\prime}$, third-neighbor tunneling along the axes.}
  \label{tab:s-params}
  \renewcommand{\arraystretch}{1.3}
  \setlength{\tabcolsep}{6pt}
  \begin{tabular}{lcc}
\toprule
Quantity & $t'/t = 0.14$ & $t'/t = 0.03$ \\
\midrule
$V_0$ & $(16.4 \pm 0.9)\,E_\mathrm{r}$ & $(8.8 \pm 0.5)\,E_\mathrm{r}$ \\
$t/h$ & $(510 \pm 10)$~Hz & $(498 \pm 11)$~Hz \\
$t'_+/t$, $t'_-/t$ & $0.127$, $0.153$ & $0.029$, $0.031$ \\
$t'/t$ (mean) & $0.140 \pm 0.003$ & $0.030 \pm 0.001$ \\
$t''/t$ & $-0.027 \pm 0.001$ & $-0.023 \pm 0.001$ \\
$U/h$ & $(5.7 \pm 0.2)$~kHz & $(5.6 \pm 0.2)$~kHz \\
$U/t$ & $11.2 \pm 0.4$ & $11.2 \pm 0.4$ \\
\bottomrule
  \end{tabular}
\end{table}

\subsection*{Detection model and correction}

Detection errors act differently on holes and particles, creating a hole--doublon asymmetry that needs to be corrected for in the estimated observables. Without a correction, hole- and doublon-conditioned correlators would differ even at $t' = 0$, where the Fermi--Hubbard model is particle--hole symmetric. For one-body densities the losses amount to a linear map that can be inverted directly, and for unconditioned two-point spin correlators to a rescaling. For correlators \emph{conditioned} on a dopant this is, however, not sufficient. A site recorded as empty is a mixture of true holes, singlons that were lost and doublons that were lost, and these three are surrounded by different spin environments. Below we describe the detection model we use and derive the resulting estimator for the dopant--spin--spin correlator and the four-point dopant-pair correlator.
\subsubsection*{Model}

Each lattice site is in one of three occupation states: doublon ($d$), singlon ($s$, spin
$\uparrow$ or $\downarrow$) or hole ($h$). We model detection as two independent processes that act
one after the other:  \emph{1) Pair loss.} A doubly occupied site loses \emph{both} atoms with probability $\eta$. We attribute this to molecule formation as the magnetic field crosses the narrow $s$-wave Feshbach resonance at 543~G before the spin separation. \emph{2) Single-atom survival.} Every atom still present is detected with survival fidelity $f$, independently of the other atoms, of its spin, and of whether it came from a singlon or a doublon. For simplicity, we assume that only loss errors contribute and use a single value for both spins $f=1-(\epsilon_{\uparrow}+\epsilon_{\downarrow} )/2$, which we approximate as $f = 0.98$. The true occupation probabilities $(d_0,s_0,h_0)$ are related to the measured probabilities via the linear model $(d_m, s_m, h_m)^{\mathsf{T}} = M\,(d_0, s_0, h_0)^{\mathsf{T}}$, with
\begin{align}
M =
\begin{pmatrix}
(1-\eta)f^2          & 0   & 0 \\
2(1-\eta)f(1-f)      & f   & 0 \\
\eta+(1-\eta)(1-f)^2 & 1-f & 1
\end{pmatrix}.
\label{eq:M}
\end{align}
The true densities follow from a single matrix inversion and the true doping is $\delta = 2d_0 + s_0 - 1$.

\subsubsection*{Calibration of the doping axis}

\begin{figure*}[tb]
  \centering
  \includegraphics[width=\linewidth]{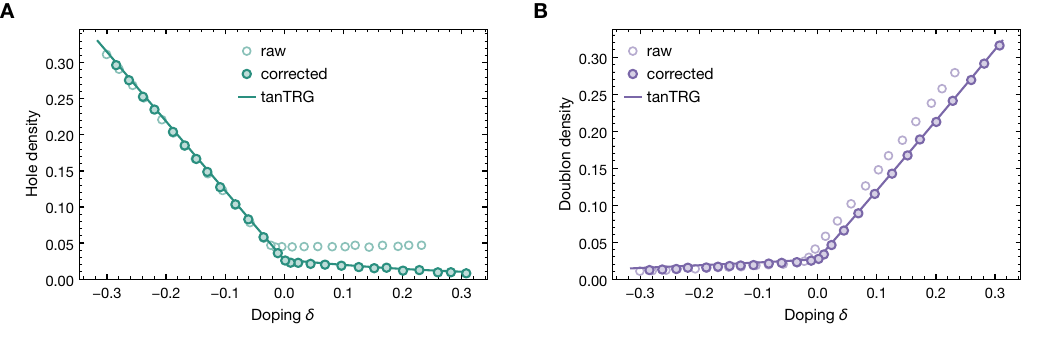}
    \caption{\textbf{Detection correction.} Hole density (\textbf{A}) and doublon density (\textbf{B}) for the doping scan of Fig.~\ref{fig:s-reservoir}C. Open symbols are raw values against the measured (uncorrected) doping. Filled symbols are corrected with $f = 0.98$ and $\eta = 0.08$ and plotted against the corrected doping. On the doublon-doped side, the raw hole density is almost constant at about $0.045$, the sum of true holes, lost singly occupied sites and lost doublons. Lines, tanTRG at $U/t = 11.2$, $t'/t = 0.14$ and $T/t = 0.25$, bulk of the $16\times4$ cylinder ($D = 4000$; bands for $T/t = 0.20$ to $0.30$ are narrower than the lines). After correction both densities follow the calculation. Error bars are bootstrap s.e.m.}
  \label{fig:s-doublonloss}
\end{figure*}

Imaging losses turn doublons into apparent holes, so the raw hole density exceeds the doublon density at the mirrored doping by about $0.03$ (Fig.~\ref{fig:s-doublonloss}). Fitting the corrected hole and doublon densities, against the corrected doping, to tanTRG at $U/t = 11.2$, $t'/t = 0.14$ and $T/t = 0.25$ (Fig.~\ref{fig:s-doublonloss}) gives $\eta = 0.08 \pm 0.02$, consistent with a comparison of parity-projected and spin-resolved images of a band insulator. We use $\eta = 0.08$ throughout. Between $T/t = 0.20$ and $0.33$ the calculated densities change by less than $0.003$. On the hole-doped side, the measured doublon density lies about $0.003$ below the calculation, independent of $\eta$. Part of the virtual doublon--hole pairs recombine during the freezing ramp~\cite{kale2022}, and residual atoms in neighboring layers of the vertical lattice create doublons and holes at a similar rate near half filling (see \emph{Limitations of the detection model}). Neither are true dopants, and both enter the hole and doublon densities, and the dopant-conditioned correlators, nearly equally for the two dopant types, so that they do not significantly affect the correlations studied here.

As a check of the doping axis we use the maximum of the nearest-neighbor spin correlation, which lies within the Mott plateau of the doping-versus-DMD1-depth curve (Figs.~\ref{fig:s-reservoir}C and \ref{fig:s-thermo}A). Since the correlations are largest at half filling, this point is the reference point for $\delta=0$. The DMD1 depth at which this maximum occurs is determined without any detection model, so the corrected doping at this depth, $\delta = 0.002$, confirms the zero of the doping axis. At fixed $\eta$, the maximum would instead lie at $\delta \approx +0.012$ for $f = 0.97$ and at $\delta \approx -0.008$ for $f = 0.99$.

\subsubsection*{Inverting the mixture site by site}
To condition on true rather than recorded dopants, we apply the inverse of $M$ to every site of every snapshot, which assigns each site a weight that depends only on how it was recorded. The weight does not reveal the true state of a single site, but averages weighted with it converge to averages over true dopants. We write the recorded state of site $\rr$ in snapshot $s$ as an indicator vector $\boldsymbol{\ind}^{(s)}(\rr) = (\ind_d, \ind_s, \ind_h)^{\mathsf T}$, whose single nonzero entry marks whether the site was \emph{recorded} as a doublon, a singlon (of either spin) or a hole. The weight for a dopant type $\kappa \in \{h, d\}$ is the corresponding component of $M^{-1}$ applied to this vector,
\begin{equation}
w_{\kappa,s}(\rr) = \big[M^{-1}\,\boldsymbol{\ind}^{(s)}(\rr)\big]_\kappa ,
\label{eq:weight}
\end{equation}
whose values for each recorded state are listed in Table~\ref{tab:s-weights}.

These weights are unbiased. For a fixed true configuration, the recorded state of a site is random, but its average over the detection process is the column of $M$ that belongs to the true state $j$ of the site. Applying $M^{-1}$ maps this column back onto $j$, so the weight averages to one for a true dopant of type $\kappa$ and to zero for every other site, $\E\big[w_\kappa(\rr)\big] = \delta_{\kappa j}$.

\begin{table}
  \centering
  \caption{\textbf{Coefficients of the dopant weights.} Contribution of a site recorded as a hole, singlon or doublon to the weights $w_h$ and $w_d$ of Eq.~\ref{eq:weight}, i.e.\ the rows of $M^{-1}$ that belong to the two dopant types.}
  \label{tab:s-weights}
  \renewcommand{\arraystretch}{1.8}
  \begin{tabular}{lcc}
\toprule
recorded state & $w_h$ & $w_d$ \\
\midrule
hole    & $1$ & $0$ \\
singlon & $-(1-f)/f$ & $0$ \\
doublon & $\dfrac{(1-\eta)(1-f)^2-\eta}{(1-\eta)f^2}$ & $\dfrac{1}{(1-\eta)f^2}$ \\
\bottomrule
\end{tabular}
\end{table}
In a hole-conditioned estimate, every site in the ROI contributes: recorded holes with weight $1$, recorded singlons with $-0.02$ and recorded doublons with $-0.09$ (for $f = 0.98$ and $\eta = 0.08$). On average, the negative weights subtract exactly the lost singlons and lost doublons contained among the recorded holes. In a doublon-conditioned estimate only recorded doublons contribute, all with the same weight, which cancels in the ratio of Eq.~\ref{eq:wavg}.

\begin{figure*}[tb]
  \centering
  \includegraphics[width=\linewidth]{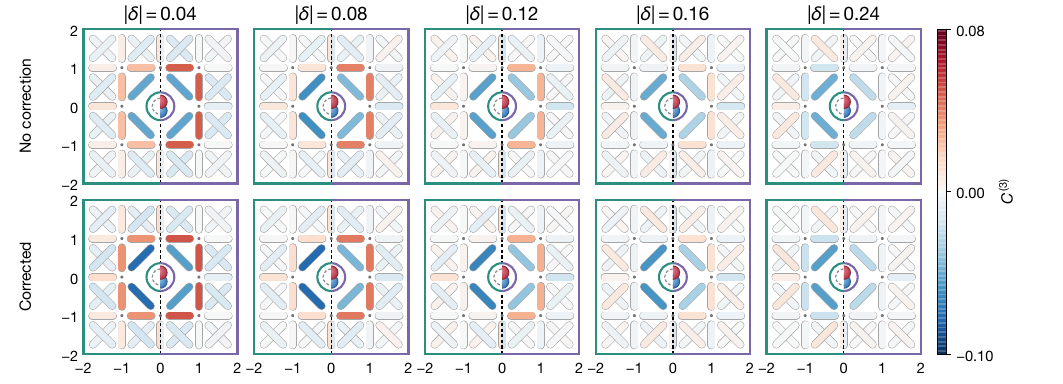}
  \caption{\textbf{Effect of the detection correction on the polaron maps.} Spin correlations around a single dopant at the center for the main lattice ($t'/t = 0.14$), without (top) and with (bottom) correction for imaging errors. Each bond shows the dopant-conditioned spin correlation $C^{(3)}(\mathbf{r},\mathbf{d})$ of Eq.~\ref{eq:c3} of the main text. The bottom row is the estimator of Eq.~\ref{eq:wavg}, as in Fig.~3 of the main text. The top row conditions on recorded holes and doublons, without the weights of Eq.~\ref{eq:weight}, and is not divided by $f^2$. Its groups are ordered by the recorded number of dopants. On the doublon side the correction reduces to a uniform rescaling by $1/f^2 \approx 1.04$. On the hole side it strengthens the correlations by a factor that grows toward half filling, from $\approx 1.1$ at $|\delta| \approx 0.24$ to $\approx 1.5$ at $|\delta| \approx 0.03$. Both rows are labeled with the corrected doping ($f = 0.98$, $\eta = 0.08$). In both rows, the eight symmetry operations of the square lattice about the dopant are combined as in Eq.~\ref{eq:wavg}.}
  \label{fig:s-polaron_imaging_correction}
\end{figure*}

\subsubsection*{Limitations of the detection model}
The lower-triangular matrix of Eq.~\ref{eq:M} describes only loss and is therefore an incomplete model of the detection process, since atoms also appear on empty sites during imaging. We compare the main-text model with three extended models, each described by a $4\times4$ matrix over (doublon, $\uparrow$, $\downarrow$, hole):
(A) layer-dependent probabilities at which atoms disappear and appear before being detected, (B) layer transfer, in which an atom moves from the spin-$\uparrow$ to the spin-$\downarrow$ layer on the same site before the first exposure, so that a spin-$\uparrow$ atom is recorded as spin-$\downarrow$ and a doublon as a hole due to parity projection, (C) a combination of (A) and (B).
In (A) and (C) we also include partial recombination of virtual doublon--hole pairs during the freezing ramp~\cite{kale2022}. All models treat different sites as independent, so a hop between neighboring sites enters only as an uncorrelated disappearance and appearance. We exclude model (B) because its corrected minority-hole densities fall well below the calculation. The most complete model, (C), assumes disappearance probabilities of up to $3.3\,\%$, appearance probabilities of up to $1.3\,\%$ and a layer-transfer probability of $1.6\,\%$. These values exceed those typical of the machine and are used here to test the upper bound of the detection correction.

We compare how each model affects the observables of Figs.~2 to 4 of the main text, $O \in \{C^{(2)}, C^{(3)}, \tilde C^{(3)}, E_{\mathcal S}/E_{\mathcal A}, C^{(4)}\}$, and their hole--doublon asymmetry $\Delta O(|\delta|) = O(-|\delta|) - O(|\delta|)$. The choice of model mainly affects the first doping bin on either side of half filling, where the true dopant density is small and comparable to detection errors. Relative to the main-text model, $C^{(3)}$ changes by at most $0.02$, and $C^{(4)}$ by at most $0.04$. In all models, $\Delta O$ has the same sign for every observable and changes by at most $2.3$~s.e.m.

The sign of the hole--doublon asymmetry is thus robust against the choice of detection model and the uncertainty of $f$. We use the loss-only model of Eq.~\ref{eq:M} in the main text because it is the simplest and gives the smallest asymmetry of all models.

\subsection*{Correlators}

We now construct estimators for the correlators of the main text that include the detection correction. Figure~\ref{fig:s-polaron_imaging_correction} compares the single-dopant maps with and without the correction.
\subsubsection*{The dopant--spin--spin correlator}
We denote the recorded state at site $\mathbf{x}$ in snapshot $s$ by $\sigma_{s,\mathbf{x}}\in\{+1,-1,0\}$, with $\sigma_{s,\mathbf{x}} = 0$ for empty and doubly occupied sites and for all sites outside the ROI, and write $v_{\mathbf{x}}=1$ if $\mathbf{x}$ lies in the ROI and $v_{\mathbf{x}}=0$ otherwise. Following the notation of the main text, a bond with bond vector $\mathbf{d}$, whose center lies at $\mathbf{r}$ relative to a dopant at $\mathbf{r}_0$, connects the two sites
\begin{equation}
  \mathbf{x}_{\pm} = \mathbf{r}_0 + \mathbf{r} \pm \mathbf{d}/2 .
\end{equation}
Within a group of snapshots, we estimate Eq.~\ref{eq:c3} of the main text, averaged over all dopants in the group, as
\begin{equation}
  C^{(3)}(\mathbf{r},\mathbf{d}) \simeq
  \frac{\sum_{s,\mathbf{r}_0} w_{\kappa,s}(\mathbf{r}_0)\,\big[\sigma_{s,\mathbf{x}_+}\sigma_{s,\mathbf{x}_-} - c_{\mathbf{x}_+\mathbf{x}_-}\big]}
       {f^2\sum_{s,\mathbf{r}_0} w_{\kappa,s}(\mathbf{r}_0)\, v_{\mathbf{x}_+}v_{\mathbf{x}_-}},
  \label{eq:wavg}
\end{equation}
with
\begin{equation}
  c_{\mathbf{x}_+\mathbf{x}_-} = \overline{\sigma_{\mathbf{x}_+}\sigma_{\mathbf{x}_-}} - \overline{\sigma}_{\mathbf{x}_+}\,\overline{\sigma}_{\mathbf{x}_-},
\end{equation}
where $\mathbf{r}_0$ runs over all ROI sites as candidate dopant positions, $w_{\kappa,s}$ is the weight of Eq.~\ref{eq:weight}, and the overline denotes the average over the snapshots of the group. Without the term with $c$, Eq.~\ref{eq:wavg} gives the bare correlation $\tilde C^{(3)}$, the first term of Eq.~\ref{eq:c3}, which Fig.~3E shows for the two spins across the dopant. For the tanTRG comparison in Fig.~3E, only the pair along the open axis of the cylinder is used (see \emph{Numerical methods}). The term with $c$ is the local background $C^{(2)}(\mathbf{r}_0+\mathbf{r},\mathbf{d})$ of Eq.~\ref{eq:c2} at the bond next to each dopant. The denominator is the weighted number of dopants for which both sites of the bond lie in the ROI. Since $\sigma$, and with it $c$, vanishes outside the ROI, the numerator sums over the same dopants, so bonds near the ROI edge are not biased toward zero.

The number of dopants varies between the snapshots of a doping bin, and snapshots with more dopants have weaker spin correlations throughout the ROI. Evaluated on a whole bin, the first term weights each snapshot by its number of dopants, whereas the snapshot averages in $c$ do not, which would leave a uniform offset of up to $0.014$ far from the dopants. We therefore divide every doping bin into eight groups of equal size, ordered by the weighted dopant number $\sum_{\mathbf{x}} w_{\kappa,s}(\mathbf{x})$ of the snapshot, and add the numerators and the denominators of Eq.~\ref{eq:wavg} over the groups before dividing, so that each group enters with its number of dopants on the bond. The eight symmetry operations of the square lattice about the dopant are combined in the same way, within the bootstrap resamples.

\subsubsection*{Four-point correlator around a dopant pair}
For two dopants at $\mathbf{r}_0\pm\mathbf{R}/2$, the conditioning weight is the product of the two single-site weights,
\begin{equation}
  W_{\kappa,s}(\mathbf{r}_0) = w_{\kappa,s}(\mathbf{r}_0+\mathbf{R}/2)\,w_{\kappa,s}(\mathbf{r}_0-\mathbf{R}/2),
  \label{eq:pairweight}
\end{equation}
which is unbiased for the true pair indicator, since each single-site weight is unbiased (see \emph{Inverting the mixture site by site}) and our detection model treats different sites as independent. We estimate Eq.~\ref{eq:c4} of the main text with Eq.~\ref{eq:wavg}, replacing $w_{\kappa,s}(\mathbf{r}_0)$ by $W_{\kappa,s}(\mathbf{r}_0)$, with $\mathbf{r}_0$ now the pair center and $\mathbf{r}$ measured from it, in the same groups of snapshots as for $C^{(3)}$. Since only the local background is subtracted, $C^{(4)}_{\mathbf{R}}(\mathbf{r},\mathbf{d})$ contains the dressing of each individual dopant as well as any joint response of the pair. Both possible orientations of each pair and the symmetry operations that map the pair onto itself are combined in the same way as for $C^{(3)}$, within the bootstrap resamples. Where both diagonals of a plaquette are shown, the maps of Fig.~4, A and B, show their average.

\subsubsection*{Spin configurations around a single dopant}
For Fig.~3F of the main text we select dopants whose four nearest neighbors are all singly occupied and classify the four spins, labeled $U$, $R$, $D$ and $L$ in cyclic order around the dopant, into four classes: $\mathcal N$, all four parallel ($U = R = D = L$, two of the sixteen states), $\mathcal A$, alternating ($U = D = -R = -L$, two states), $\mathcal S$, split into two parallel pairs ($U = R = -D = -L$ and its rotations, four states), and $\mathcal F$, one spin opposite to the other three (eight states). With $P_c^{(\kappa)}$ the probability of class $c$ around a dopant of type $\kappa$ and $P_c^{(\mathrm{s})}$ the same probability around a singly occupied site in the same snapshots and analysis region, the enhancement $E_c = P_c^{(\kappa)}/P_c^{(\mathrm{s})}$ measures how the dopant changes the weight of the class, and $E_{\mathcal S}/E_{\mathcal A} = 1$ for a dopant that leaves the configuration of its neighbors unchanged.

\subsection*{Numerical methods}

\subsubsection*{Determinant quantum Monte Carlo}

\begin{figure*}[tb]
  \centering
  \includegraphics[width=\linewidth]{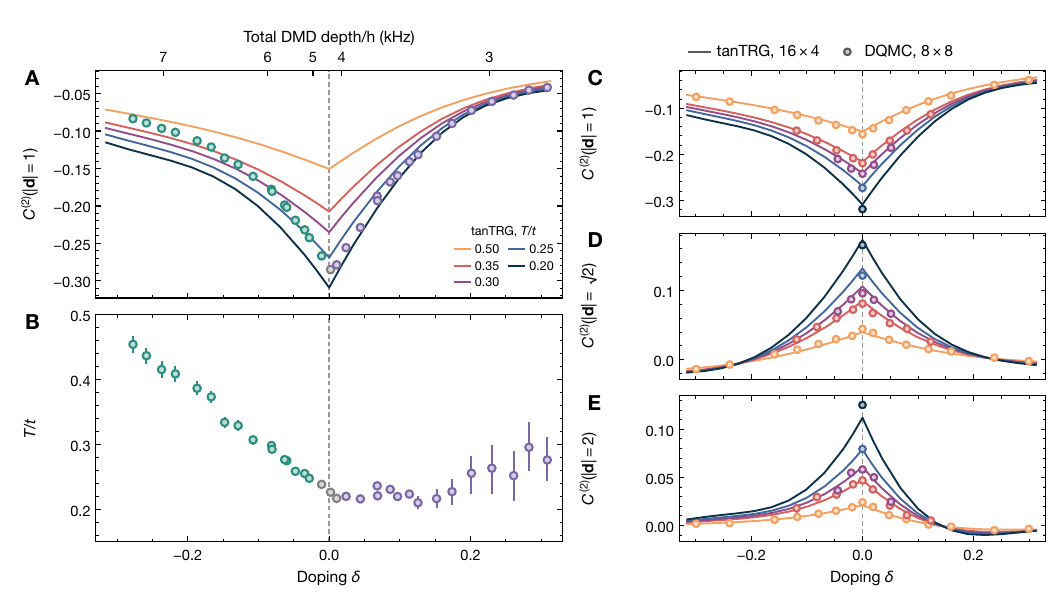}
      \caption{\textbf{Thermometry.} (\textbf{A} and \textbf{B}) Temperature against doping. (A) Nearest-neighbor spin correlation $C^{(2)}(|\mathbf d| = 1)$. Symbols, measured and divided by $f^2$ as in Fig.~2 of the main text. Lines, tanTRG as in (C), for $T/t = 0.5$ (orange) to $0.20$ (dark blue). The top axis gives the total DMD depth at which each doping was reached in the run of Fig.~\ref{fig:s-reservoir}C. (B) Inferred temperature at each chemical potential, defined as the temperature at which tanTRG at the same $t'$ and doping reproduces the measured $C^{(2)}(|\mathbf d| = 1)$. Error bars follow from the statistical error of the measured correlator. (\textbf{C} to \textbf{E}) Benchmark of the tensor-network calculations. Spin correlation $C^{(2)}$ against doping at $|\mathbf d| = 1$ (C), $\sqrt2$ (D) and $2$ (E), all at $t'/t = 0.14$. Lines, tanTRG in the bulk of the $16\times4$ cylinder at $U/t = 11.2$, with the bonds at $|\mathbf d| = 1$ and $2$ along the open axis as in Fig.~2 of the main text. Symbols, DQMC on the $8\times8$ torus at $U/t = 11$. Colors from $T/t = 0.5$ (orange) to $0.20$ (dark blue). The control lattice is shown in Fig.~\ref{fig:s-thermo-control}.}
  \label{fig:s-thermo}
\end{figure*}

Determinant quantum Monte Carlo (DQMC) simulations of the isotropic Hubbard model with $U/t = 11$ and $t'/t = 0.14$ were performed with SmoQyDQMC 2.0.12~\cite{SmoQyDQMC,SmoQyDQMCr20} on an $8\times8$ lattice with periodic boundary conditions, using a time step $\Delta\tau = 0.02$. Each run comprised $2\,000$ thermalization sweeps and $50\,000$ measurement sweeps. Statistical errors were obtained by jackknife resampling over $25$ bins. At half filling and $T/t \le 0.25$, each point is instead the mean of six independent runs, with the standard error of the mean as its uncertainty. The finite time step and the finite lattice both overestimate short-range correlations, by about $3\,\%$ in total.

\subsubsection*{Finite-temperature tensor networks}

The finite-temperature calculations use the tangent-space tensor renormalization group (tanTRG) \cite{li2023tantrg} at fixed particle number \cite{li2026fixedn}, with U(1) charge and SU(2) spin symmetry and a bond dimension of $D = 4000$ states, implemented in FiniteMPS.jl \cite{finitemps}. All observables are exact expectation values of the thermal density operator, converted to the $\sigma^z = \pm1$ convention of the experiment. We use a $16\times4$ cylinder, open along its length and periodic around its four legs, at $U/t = 11.2$ and $t'/t = 0.14$, and for the control at $U/t = 11$, $t'/t = 0.03$ and $t''/t = -0.03$. The reference at $t' = t'' = 0$ in Fig.~\ref{fig:s-control} is at $U/t = 11$ and the same $D$. Correlators are evaluated in the bulk of the cylinder (columns 3 to 14), those at $|\mathbf d| = 1$ and $2$ along the open axis.

The calculations are limited in two ways. Increasing $D$ from $2000$ to $4000$ strengthens the correlations along the open axis, by up to $0.014$ at $|\mathbf d| = 1$, and increasing it further to $D = 6000$ adds about $0.4$ times as much. Compared with DQMC (see \emph{Thermometry}), the remaining shift is about $1\,\%$ at $T/t = 0.25$ and a few percent at lower temperatures. In addition, a four-leg cylinder differs from the plane. Its circumference is finite, and its periodic and open boundaries restrict the configurations available to the dopant-conditioned correlators, which may change the balance between competing spin arrangements at low temperature. We therefore use the calculations as a reference for how the correlations change with doping and distance, not as a quantitative prediction for the two-dimensional system. Geometries closer to the experiment, for example with open boundaries in both directions, and larger bond dimensions would allow a more stringent comparison.

\subsection*{Thermometry}

\subsubsection*{Benchmark of the tensor-network calculations}

\begin{figure*}[tb]
  \centering
  \includegraphics[width=\linewidth]{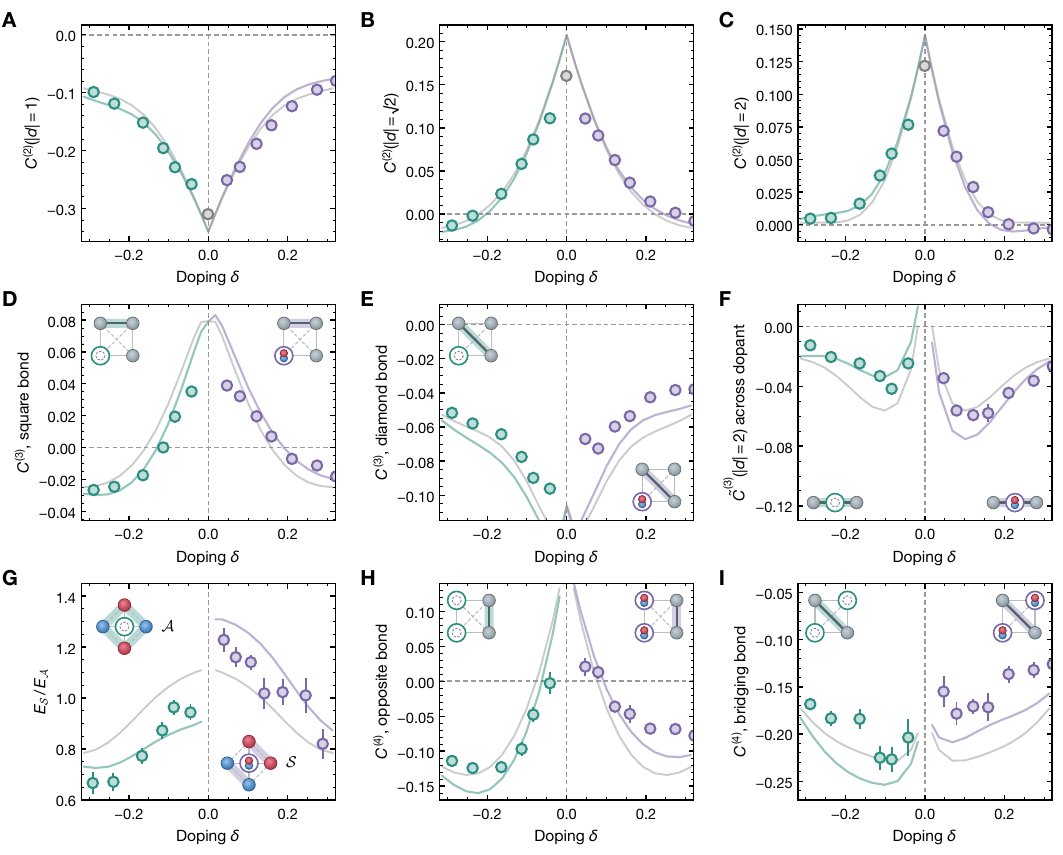}
  \caption{\textbf{Control lattice at $t'/t = 0.03$.} The doping-dependent quantities of Figs.~2 to 4 of the main text for the control lattice. (\textbf{A} to \textbf{C}) Spin correlation $C^{(2)}$ at $|\mathbf d| = 1$, $\sqrt2$ and $2$ (Fig.~2). (\textbf{D} to \textbf{G}) $C^{(3)}$ on the square (D) and the diamond (E) bond, the bare correlation of the two spins at $|\mathbf d| = 2$ across a dopant (F) and $E_{\mathcal S}/E_{\mathcal A}$ (G) (Fig.~3, C to F). (\textbf{H} and \textbf{I}) $C^{(4)}$ on the nearest-neighbor bonds opposite the axial pair (H) and on the bond bridging the diagonal pair (I) (Fig.~4, C and D). Data in doping bins of $0.04$. Colored lines, tanTRG at $t'/t = +0.03$, $t''/t = -0.03$ and $U/t = 11$ on the $16\times4$ cylinder ($D = 4000$) at $T/t = 1/6$, within the range of temperatures inferred for the control (Fig.~\ref{fig:s-thermo-control}). Gray lines, $t' = t'' = 0$ at $T/t = 1/6$ on the same cylinder ($U/t = 11$, $D = 4000$), for which both doping sides coincide. Insets as in the main text. Panels D to I use the axis ranges of Figs.~3C to F and 4C, D of the main text.}
  \label{fig:s-control}
\end{figure*}

We determine the temperature by comparing the measured spin correlations with tanTRG calculations of the same model (see \emph{Numerical methods}). To check these calculations, which are carried out at a finite bond dimension on a four-leg cylinder, we compare them with determinant quantum Monte Carlo (DQMC) on an $8\times8$ torus at $U/t = 11$ and the same $t'/t$ (Fig.~\ref{fig:s-thermo}, C to E). DQMC has no truncation error, but its average sign drops with doping and with decreasing temperature, so we use it across the doping range at $T/t = 1/2$, for $|\delta| \le 0.12$ at $T/t = 1/3$, for $|\delta| \le 0.05$ at $T/t = 0.29$, and at half filling at lower temperatures. Where tanTRG has no calculated temperature, at $T/t = 1/3$ and $0.29$, its values are interpolated linearly in $T$ between the neighboring calculated temperatures.
The nearest-neighbor correlation, on which the thermometry is based, is weaker in tanTRG than in DQMC at every point, by at most $4\,\%$ at half filling, $6\,\%$ for $|\delta| \le 0.25$ and $9\,\%$ at $\delta = 0.3$. Part of this difference comes from the interaction strength, $U/t = 11.2$ in tanTRG and $11$ in DQMC, which accounts for about $1\,\%$, and part from the $8\times8$ torus, which overestimates short-range correlations by $1$ to $3\,\%$ (see \emph{Numerical methods}). The diagonal correlation agrees to within $0.01$, about $10\,\%$ near half filling, and deviates more in relative terms at larger doping, where it is small and changes sign. At $|\mathbf d| = 2$ the bond along the open axis agrees with DQMC within about two standard errors down to $T/t = 0.25$ and lies about $10\,\%$ below it at $T/t = 0.20$. Around the circumference of a four-leg cylinder, a bond of length two connects antipodal sites of the ring, which are linked by two equivalent paths, and at half filling its correlation lies $50$ to $80\,\%$ above DQMC. We therefore use the bonds along the open axis at $|\mathbf d| = 1$ and $2$ throughout.

\subsubsection*{Temperature against doping}

\begin{figure}[tb]
  \centering
  \includegraphics[width=\columnwidth]{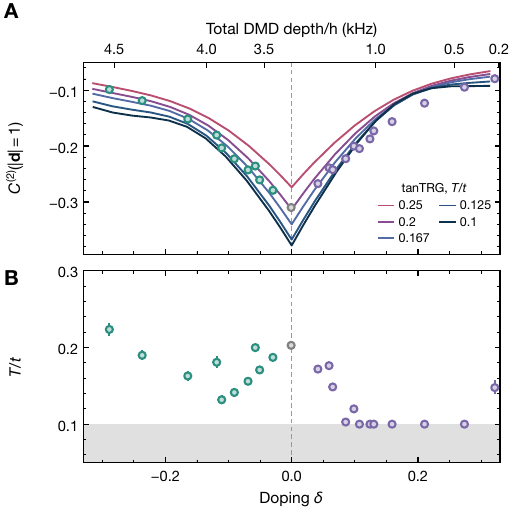}
  \caption{\textbf{Thermometry of the control lattice.} (\textbf{A}) Nearest-neighbor spin correlation $C^{(2)}(|\mathbf d| = 1)$ of the control lattice ($t'/t = 0.03$). Symbols, measured and divided by $f^2$. Lines, tanTRG in the bulk of the $16\times4$ cylinder ($D = 4000$) at $U/t = 11$, $t'/t = 0.03$ and $t''/t = -0.03$, bond along the open axis, for $T/t = 0.25$ to $0.10$. The top axis gives the total DMD depth at which each doping was reached. (\textbf{B}) Inferred temperature at each chemical potential, obtained as in Fig.~\ref{fig:s-thermo}B. Doublon-doped data at $0.1 < \delta < 0.3$ are more strongly correlated than the calculation at the lowest computed temperature (upper edge of the gray region at $T/t = 0.10$) and are drawn there. Error bars follow from the statistical error of the measured correlator.}
  \label{fig:s-thermo-control}
\end{figure}

For every chemical potential in Fig.~2 of the main text, we compare the measured nearest-neighbor spin correlation $C^{(2)}(|\mathbf d| = 1)$, averaged over the $x$ and $y$ bonds and divided by $f^2$ as in that figure, with tanTRG on the $16\times4$ cylinder at $U/t = 11.2$ and $t'/t = 0.14$, using the bulk value of the same correlator along the open axis at the same doping. At each computed temperature, $T/t = 0.5$, $0.4$, $0.35$, $0.30$, $0.25$, $0.20$, $1/6$, $0.15$, $0.125$ and $0.10$, the calculated correlator is interpolated linearly in doping to the measured $\delta$. The inferred temperature at a given chemical potential is the value of $T/t$ at which the calculated correlator equals the measured one, interpolated linearly between the two neighboring computed temperatures. Error bars are the shifts in $T/t$ produced by moving the measured correlator by $\pm1$ s.e.m.

Figure~\ref{fig:s-thermo}A shows the measured correlator together with the calculated ones, and Fig.~\ref{fig:s-thermo}B shows the resulting temperatures. The data were taken in two separate runs, which give the same temperatures at the same doping within their error bars. At half filling we find $T/t = 0.22$ to $0.24$. On the doublon side, the temperature stays between $T/t = 0.21$ and $0.24$ up to $\delta \approx 0.17$ and lies between $0.25$ and $0.30$ beyond, with larger uncertainties because the calculated correlator depends only weakly on temperature there. On the hole side, it rises from $T/t = 0.25$ at $\delta = -0.03$ to $0.33$ at $\delta = -0.15$ and $0.45$ at $\delta = -0.28$. Within $-0.15 < \delta < 0.3$, the inferred temperatures lie between $T/t = 0.21$ and $0.33$, the range spanned by the temperature bands drawn with every theory curve, and we quote $T/t \approx 0.20$ to $0.33$ in the main text. The doping dependences in Figs.~3 and 4 extend beyond this window, where the hole side reaches $T/t \approx 0.45$.

Two caveats apply. First, the comparison uses a single observable, the nearest-neighbor correlation, and returns the temperature at which the model reproduces it. The result is therefore an estimate that assumes the model rather than an independent calibration. Second, at the bond dimension used the nearest-neighbor correlation along the open axis is not fully converged (see \emph{Numerical methods}), which biases the inferred temperatures low. At half filling the bias is below $0.005\,t$, as the comparison with DQMC confirms. In the doped regime, the calculation at $D = 6000$ raises the inferred temperature by about $0.015\,t$ at $|\delta| \approx 0.09$, and the shift to infinite bond dimension may be a few times larger.

At equal $|\delta|$ the hole side is warmer than the doublon side, by up to $0.1\,t$ around $|\delta| \approx 0.13$. Hole doping is reached with a higher DMD1 depth, and the temperature rises with this depth, which we attribute to technical heating by the DMD potential. The hole--doublon comparisons of the main text at matched $|\delta|$ are subject to this uncertainty, which lies within the temperature bands of the theory curves.

\subsection*{Control measurement at small \texorpdfstring{$t^\prime$}{t'}}
The control lattice ($t'/t = 0.03$) is the fully interfering configuration $\theta = 90^\circ$ at a lower lattice power, with nearest-neighbor tunneling and interaction close to those of the main lattice (Table~\ref{tab:s-params}). Its third-neighbor tunneling along the axes, $t''/t = -0.023$, is comparable in magnitude to $t'$. Like $t'$, $t''$ connects sites of the same sublattice, so it changes sign under the particle--hole transformation. The control lattice therefore breaks particle--hole symmetry as well, and we use it as a reference measurement at smaller $t'$.

Figure~\ref{fig:s-control} shows the doping dependence of the quantities of Figs.~2 to 4 of the main text for the control lattice, together with tanTRG calculations close to the calibrated Hubbard parameters. In the two-point correlations, the hole--doublon differences on nearest-neighbor and diagonal bonds largely vanish (Fig.~\ref{fig:s-control}, A and B), and on the doublon side $C^{(2)}(|\mathbf d| = 2)$ reaches zero only near $\delta \approx 0.2$, compared with $\delta_0 = 0.13$ in the main lattice (Fig.~\ref{fig:s-control}C). The dopant-conditioned correlators, in contrast, remain asymmetric, with the same sign as in the main lattice for every observable and a smaller magnitude in most doping bins (Fig.~\ref{fig:s-control}, D to I). The calculation at $t'/t = 0.03$ reproduces this sign for every observable.

\subsubsection*{Thermometry of the control lattice}
For the control lattice, the procedure of the main lattice (see \emph{Thermometry}) uses tanTRG on the $16\times4$ cylinder at $U/t = 11$, $t'/t = 0.03$ and $t''/t = -0.03$, again with the bond along the open axis (Fig.~\ref{fig:s-thermo-control}). The comparison gives $T/t \approx 0.20$ at half filling and lower temperatures on both doped sides, down to $T/t \approx 0.13$ to $0.16$ for $0.07 \lesssim |\delta| \lesssim 0.17$.
On the doublon side, for $0.1 < \delta < 0.3$, the measured correlation exceeds the calculated value even at the lowest computed temperature, $T/t = 0.10$. In this range, the calculated bond correlation along the open axis depends only weakly on temperature. We attribute this to incomplete convergence in $D$ at these low temperatures and therefore assign no temperature.

\section*{Supplementary Text}

\subsection*{Particle--hole mapping of the \texorpdfstring{$t$--$t^\prime$}{t-t'} Hubbard model}
We write the Hamiltonian of Eq.~\ref{eq:H} of the main text, with nearest-neighbor (NN) tunneling $t$,
next-nearest-neighbor (NNN) tunneling $t'$ and on-site interaction $U$, together with a chemical potential $\mu$,
\begin{equation}
  \hat H = \hat H_{\mathrm{NN}} + \hat H_{\mathrm{NNN}} + \hat H_{\mathrm{int}} + \hat H_{\mu},
  \label{eq:s-H}
\end{equation}
with
\begin{align}
  \hat H_{\mathrm{NN}}  &= -t \sum_{\langle i,j\rangle,\sigma}
                           \left(\hat c^\dagger_{i\sigma}\hat c_{j\sigma} + \text{h.c.}\right),
                           \\
  \hat H_{\mathrm{NNN}} &= -t' \sum_{\langle\!\langle i,j\rangle\!\rangle,\sigma}
                           \left(\hat c^\dagger_{i\sigma}\hat c_{j\sigma} + \text{h.c.}\right),
                           \\
  \hat H_{\mathrm{int}} &= U \sum_i \hat n_{i\uparrow}\hat n_{i\downarrow},
                           \\
  \hat H_{\mu}          &= -\mu \sum_i \hat n_i ,
                           \qquad \hat n_i = \hat n_{i\uparrow} + \hat n_{i\downarrow},
\end{align}
where $\langle i,j\rangle$ runs over nearest-neighbor pairs and $\langle\!\langle i,j\rangle\!\rangle$ over diagonal pairs.
The doping is $\delta = \langle \hat n \rangle - 1$, with $\delta<0$ ($\delta>0$) for hole (doublon) doping.

\subsubsection*{Particle--hole transformation}
Let $\epsilon_i = (-1)^{x_i+y_i}$ be the sublattice sign and define the unitary
particle--hole (PH) transformation
\begin{equation}
  \hat{\mathcal C}\,\hat c_{i\sigma}\,\hat{\mathcal C}^{-1} = \epsilon_i\, \hat c^\dagger_{i\sigma}.
\end{equation}
It maps $\hat n_{i\sigma}\to 1-\hat n_{i\sigma}$, hence $\hat n_i \to 2-\hat n_i$, and
$\hat c^\dagger_{i\sigma}\hat c_{j\sigma}\to -\epsilon_i\epsilon_j\,\hat c^\dagger_{j\sigma}\hat c_{i\sigma}$
for $i\neq j$.
NN sites lie on opposite sublattices ($\epsilon_i\epsilon_j=-1$), diagonal neighbors on the
same sublattice ($\epsilon_i\epsilon_j=+1$). The four terms of Eq.~\ref{eq:s-H} therefore
transform as
\begin{align}
  \hat H_{\mathrm{NN}}  &\;\longrightarrow\; \hat H_{\mathrm{NN}}, \nonumber\\
  \hat H_{\mathrm{NNN}} &\;\longrightarrow\; -\hat H_{\mathrm{NNN}}, \nonumber\\
   \hat H_{\mathrm{int}} &\;\longrightarrow\; \hat H_{\mathrm{int}} - U\sum_i \hat n_i + U N_\mathrm{s}, \nonumber\\
  \hat H_{\mu}          &\;\longrightarrow\; -\hat H_{\mu} - 2\mu N_\mathrm{s}, \label{eq:PH_transform}
\end{align}
with $N_\mathrm{s}$ the number of sites. The transformation of $\hat H_{\mathrm{int}}$ follows from
$\hat n_{i\uparrow}\hat n_{i\downarrow}\to(1-\hat n_{i\uparrow})(1-\hat n_{i\downarrow})
= \hat n_{i\uparrow}\hat n_{i\downarrow}-\hat n_i+1$. The density terms in the last two rows of Eq.~\ref{eq:PH_transform} combine to
$-(U-\mu)\sum_i \hat n_i$, so that
\begin{equation}
  \hat{\mathcal C}\,\hat H(t,t',U,\mu)\,\hat{\mathcal C}^{-1}
  = \hat H(t,-t',U,\,U-\mu) + (U-2\mu)N_\mathrm{s} .
\end{equation}
The PH transformation thus maps $\delta\to-\delta$ and $t'\to-t'$ simultaneously. For $t'=0$ the Fermi--Hubbard model is PH symmetric about half filling ($\mu=U/2$). A finite $t'$ breaks this symmetry: hole doping at $+t'$ is equivalent to doublon doping at $-t'$, so at fixed $t'$ the two doping sides are not equivalent.

\end{document}